\documentclass[11pt,a4paper]{article}
\usepackage{fullpage}
\usepackage{xcolor,graphicx,tikz}
\usetikzlibrary{arrows.meta,fit}
\definecolor{darkgreen}{RGB}{0,60,0}
\usepackage{amssymb,amsmath,amsthm,extpfeil}
\SetSymbolFont{stmry}{bold}{U}{stmry}{m}{n}
\usepackage{bm}
\usepackage[normalem]{ulem}
\usepackage{comment}
\usepackage{enumitem}

\newcommand\eps{\varepsilon}

\newcommand{\class}[1]{\ensuremath{\mathbf{{#1}}}}
\renewcommand{\P}{\class{P}}

\newcommand{\FP}{\class{FP}}
\newcommand{\FZPP}{\class{FZPP}}
\newcommand{\pr}{\class{pr}}

\newcommand{\OLtP}{\class{OL_2^{\class{\scriptscriptstyle P}}}}

\newcommand{\LtP}{\class{L_2^{\class{\scriptscriptstyle P}}}}

\newcommand{\StP}{\class{S_2^{\class{\scriptscriptstyle P}}}}
\newcommand{\OtP}{\class{O_2^{\class{\scriptscriptstyle P}}}}

\newcommand{\NP}{\class{NP}}
\newcommand{\ONP}{\class{ONP}}
\newcommand{\OMA}{\class{OMA}}
\newcommand{\sOMA}{\class{sOMA}}
\newcommand{\OMIN}{\class{OMIN}}
\newcommand{\RP}{\class{RP}}
\newcommand{\PH}{\class{PH}}

\newcommand{\Ppoly}{\class{P/poly}}

\newcommand{\MA}{\class{MA}}
\newcommand{\ZPP}{\class{ZPP}}
\newcommand{\BPP}{\class{BPP}}

\newcommand{\prRP}{\class{prRP}}

\newcommand{\prONP}{\class{prONP}}
\newcommand{\prOMA}{\class{prOMA}}
\newcommand{\prOtP}{\class{prO_2^{\class{\scriptscriptstyle P}}}}
\newcommand{\prStP}{\class{prS_2^{\class{\scriptscriptstyle P}}}}
\newcommand{\prMA}{\class{prMA}}
\newcommand{\OprMA}{\class{OprMA}}
\newcommand{\sOprMA}{\class{sOprMA}}

\newcommand{\UP}{\class{UP}}
\newcommand{\OUP}{\class{OUP}}

\newcommand{\OUH}{\class{OUH}}
\newcommand{\POUH}{\class{OUH_\bullet}}
\newcommand{\POUHK}{\class{OU\Sigma_\bullet}}
\newcommand{\PUH}{\class{UH_\bullet}}

\newcommand{\TALLY}{\class{TALLY}}

\newcommand{\OUM}{\class{OUM}}
\newcommand{\co}{\class{co}\textbf{-}}

\newcommand{\SOUP}{\class{SOUP}}

\newcommand{\OUSigmaP}[1]{\class{OU\Sigma_{#1}^{\class{\scriptscriptstyle P}}}}

\newcommand{\dontknow}{\mathord{?}}
\newcommand\ftref[1]{T\ref{#1}}
\newcommand\fcref[1]{C\ref{#1}}
\newcommand\flref[1]{L\ref{#1}}
\newcommand\fpref[1]{P\ref{#1}}
\makeatletter
\newcommand*\bigcdot{\mathpalette\bigcdot@{.5}}
\newcommand*\bigcdot@[2]{\mathbin{\vcenter{\hbox{\scalebox{#2}{$\m@th#1\bullet$}}}}}
\makeatother
\renewcommand{\dot}{\bigcdot}

\newcommand{\dexists}{\exists\dot}

\newcommand{\douexists}{\exists_{\class{ou}}\dot}

\newcommand{\bit}{\{0,1\}}
\newcommand{\BP}{\class{BP}\dot}
\newcommand{\R}{\class{R}\dot}
\DeclareFontShapeChangeRule{it}{sc}{sc}{sc}
\newcommand{\problem}[1]{\ensuremath{\textsc{#1}}}
\newcommand{\SAT}{\problem{SAT}}

\newcommand{\YES}{\problem{\tiny YES}}
\newcommand{\NO}{\problem{\tiny NO}}
\usepackage{caption}
\usepackage[colorlinks, citecolor=blue, linkcolor=blue!50!black]{hyperref}
\numberwithin{equation}{section}
\newtheorem{theorem}{Theorem}[section]
\newtheorem{claim}[theorem]{Claim}

\newtheorem{corollary}[theorem]{Corollary}
\newtheorem{definition}[theorem]{Definition}

\newtheorem{lemma}[theorem]{Lemma}

\newtheorem{remark}[theorem]{Remark}
\newtheorem{proposition}[theorem]{Proposition}
\definecolor{newblue}{RGB}{0,60,210}
\definecolor{prmagreen}{RGB}{0,100,0}
\tikzset{
  cls/.style={font=\footnotesize, inner sep=2pt, align=center},
  triv/.style={-{Stealth[length=1.6mm]}, draw=gray!60, line width=0.4pt},
  known/.style={-{Stealth[length=2mm]}, draw=black, line width=0.75pt},
  first/.style={-{Stealth[length=2.4mm]}, draw=newblue, line width=1.3pt},
  other/.style={-{Stealth[length=2mm]}, draw=green!50!black, line width=0.75pt},
  group/.style={draw=gray!50, dashed, rounded corners, inner sep=5pt},
  rep/.style={draw=gray!70, dotted, rounded corners=1pt, inner sep=2pt},
  eqtriv/.style={draw=gray!60, double=white, double distance=1.1pt, line width=0.4pt},
  eqknown/.style={draw=black, double=white, double distance=1.3pt, line width=0.6pt},
  eqfirst/.style={draw=newblue, double=white, double distance=1.5pt, line width=0.9pt},
  eqother/.style={draw=green!50!black, double=white, double distance=1.3pt, line width=0.6pt},
  sugg/.style={dash pattern=on 6pt off 3pt},
  rt/.style={font=\fontsize{7}{8}\selectfont, inner sep=1pt, text=black!80},
  more/.style={-{Stealth[length=2mm]}, draw=magenta!85!black, line width=0.75pt},
  eqmore/.style={draw=magenta!85!black, double=white, double distance=1.3pt, line width=0.6pt},
  ai/.style={-{Stealth[length=2mm]}, draw=red!85!black, line width=0.75pt},
  eqai/.style={draw=red!85!black, double=white, double distance=1.3pt, line width=0.6pt},
  nonobl/.style={text=gray},
  prma/.style={text=prmagreen}
}
\title{Randomized computations with input-oblivious oracles}
\author{Edward A. Hirsch\thanks{Department of Computer Science, Ariel University, Israel. This research was conducted with the support of the State of Israel, the Ministry of Immigrant Absorption, and the Center for the Absorption of Scientists. Email: {\tt edwardh@ariel.ac.il}} \and Ilya Volkovich\thanks{Computer Science Department, Boston College, Chestnut Hill, MA.
    Email: {\tt ilya.volkovich@bc.edu}}}
\date{December 29, 2026}
\begin{document}
\maketitle

\begin{abstract}
In input-oblivious versions of proof systems~\cite{CR06,FSW09,GM15}, the proof (witness, certificate) depends only on the length of the input. We study randomized computations with oracles from input-oblivious classes and randomized operators applied to such classes. In particular, we show the following.
\begin{itemize}
\item A bounded-error computation with an oracle in $\ONP$ can be simulated by a zero-error computation with loose access to a promise problem in $\prONP$: $\BPP^{\ONP}\subseteq\ZPP^{\prONP}$.
The class of languages $\ZPP^{\prONP}$ is closed under bounded-error (and not just zero-error) polynomial-time reductions and contains $\OMA\cap\co\OMA$.
\item In bounded-error computations, oracles in the input-oblivious Merlin--Arthur promise problem classes $\prOMA$ and $\sOprMA$~\cite{HV26b} can be replaced by oracles in $\prONP$ and $\ONP$, respectively. Here $\sOprMA$ is a ``strict'' version of $\prOMA$: for every input, even outside the ``yes'' set, and every random string, the oblivious proof is accepted whenever some proof is accepted.
\item Randomized dot-operators applied to the input-oblivious versions of $\NP$ and $\UP$ give $\R\prONP=\ONP$, $\co\R\prONP=\OMA$, $\co\R\ONP=\sOMA$, where $\sOMA$ is the class of languages in $\sOprMA$, and $\BP\pr\OUP=\OUP^{\BPP}$. The last class is contained in $\OMA$.
\item The class $\OMIN$
\cite{HVW26} is closed under input-oblivious unambiguous oracle computations: $\OUP^{\OMIN}=\OMIN$. Hence $\OMIN$ contains $\OUP^{\BPP}$.
\item Bounded-error computations with oracles in the loose input-oblivious unambiguous hierarchy~\cite{Hir26} can be simulated deterministically with a promise Merlin--Arthur oracle, and they are in $\OMIN$: $\BPP^{\pr\POUH}\subseteq\P^{\prMA}\cap\OMIN$.
\item A bounded-error computation with loose access to a promise problem in $\prONP$ can be simulated deterministically with a promise Merlin--Arthur oracle: $\BPP^{\prONP}\subseteq\P^{\prMA}$.
It is a rare example of a nontrivial containment of an input-oblivious class in a ``normal'' class.
\item We also discuss the situation where ``loose access'' and ``access through a consistent language'' to a promise problem oracle might be different.
\end{itemize}
\end{abstract}
\section*{AI disclosure}
We worked with various models of ChatGPT and Claude as with coauthors. We do not include them in the author list because of the current standards of the community and because they cannot be made responsible for the article. We, the authors, are responsible for the text.

\clearpage
\tableofcontents

\section{Introduction}\label{sec:intro}

In an input-oblivious version of a proof system, all positive inputs of the same length share the same proof. Chakaravarthy and Roy~\cite{CR06} introduced the input-oblivious version $\OtP$ of the symmetric alternation class $\StP$ of Canetti~\cite{Can96} and Russell and Sundaram~\cite{RS98}; Fortnow, Santhanam, and Williams~\cite{FSW09} introduced the input-oblivious versions $\ONP$ and $\OMA$ of $\NP$ and $\MA$; additional classes have been considered by Goldreich and Meir~\cite{GM15}.
These classes are defined uniformly, but they are contained in $\Ppoly$, since input-oblivious proofs can serve as trusted non-uniform advice. They appear as collapse classes in Karp--Lipton-style theorems (see~\cite[Theorem~6.19]{AB09} for the theorem of Karp and Lipton); for example, if $\NP\subseteq\Ppoly$, then $\PH=\OtP$~\cite{CR06}, and the smallest known collapse classes are input-oblivious~\cite{HV26b}. They also appear as classes with fixed-polynomial circuit lower bounds (for example, $\OMIN$~\cite{HVW26}). Recent work added more input-oblivious classes; we recall them below where we use them.

\begin{figure}[p]
\centering
\begin{tikzpicture}[x=1cm,y=0.85cm]
\node[cls] (oup)     at (-0.15,0)      {$\OUP$};
\node[cls] (croup)   at (-0.15,4)      {$\co\R\pr\OUP$};
\node[cls] (oupcorp) at (-0.15,7.5)    {$\OUP^{\co\RP[1]}$};
\node[cls] (oupbone) at (-0.15,11.5)   {$\OUP^{\BPP[1]}$};
\node[cls] (oupb)    at (-0.15,13)     {$\OUP^{\BPP}$};
\node[cls] (bpoup)   at (2.15,13)   {$\BP\pr\OUP$};
\node[cls] (roup)    at (2.15,0)    {$\R\pr\OUP$};
\node[cls] (rponp)   at (4.4,0)   {$\R\pr\ONP$};
\node[cls] (onp)     at (6.4,0)    {$\ONP$};
\node[cls] (cronp)   at (6.4,4)    {$\co\R\ONP$};
\node[cls] (soma)    at (8.6,4)    {$\sOMA$};
\node[cls] (bponp)   at (6.4,6.4)  {$\BP\ONP$};
\node[cls] (bpponp)  at (6.4,13)   {$\BP\pr\ONP$};
\node[cls] (oma)     at (8.6,13)   {$\OMA$};
\node[cls] (crponp)  at (6.4,15)   {$\co\R\pr\ONP$};
\node[cls] (omacoma) at (8.6,8.8)  {$\OMA\cap\co\OMA$};
\node[cls] (oupomin) at (-0.05,18)   {$\OUP^{\OMIN}$};
\node[cls] (euomin)  at (-0.05,19.5) {$\douexists\OMIN$};
\node[cls] (omin)    at (2.15,19.5) {$\OMIN$};
\node[cls] (otp)     at (10.35,19.5) {$\OtP$};
\node[cls] (Bprouh)  at (2.15,17.5) {$\BPP^{\pr\POUH}$};
\node[cls] (Ponp)    at (10.35,0)    {$\P^{\ONP}$};
\node[cls] (Zonp)    at (10.35,2.2)  {$\ZPP^{\ONP}$};
\node[cls] (Bonp)    at (10.35,6.4)  {$\BPP^{\ONP}$};
\node[cls] (Zpronp)  at (10.35,10.2) {$\ZPP^{\prONP}$};
\node[cls] (Bpronp)  at (10.35,15.5) {$\BPP^{\prONP}$};
\node[cls] (Bpro2p)  at (10.35,18.3) {$\BPP^{\prOtP}$};
\node[cls] (Bzpronp) at (11.85,11.6) {$\BPP^{\ZPP^{\prONP}}$};
\node[cls] (Pso)     at (12.85,4)    {$\P^{\sOprMA}$};
\node[cls] (Bso)     at (12.85,6.4)  {$\BPP^{\sOprMA}$};
\node[cls] (Ppro)    at (12.85,13)   {$\P^{\prOMA}$};
\node[cls] (Bproma)  at (12.85,15.5) {$\BPP^{\prOMA}$};
\node[cls,prma] (Pprma) at (13.7,17.5) {$\P^{\prMA}$};
\draw[triv]  (oup) -- (roup);
\draw[triv]  (oup) -- (croup);
\draw[first] (croup) -- node[rt,right]{\fpref{prop:oup-cor}} (oupcorp);
\draw[triv]  (oupcorp) -- (oupbone);
\draw[triv]  (oupbone) to[bend left=35] (oupb);
\draw[first] (oupb) to[bend left=35] node[rt,right]{\ftref{th:oup-bpp}} (oupbone);
\draw[eqfirst] (oupb) -- node[rt,above=2pt]{\ftref{th:oup-bpp}} (bpoup);
\draw[triv]  (roup) -- (bpoup);
\draw[triv]  (roup) -- (rponp);
\draw[triv]  (bpoup) -- (bpponp);
\draw[triv]  (bpoup) -- (Bprouh);
\draw[eqknown] (oupomin) -- node[rt,left=2pt]{\cite{HVW26}} (euomin);
\draw[eqfirst] (euomin) -- node[rt,above=2pt]{\flref{lem:ou-omin-closure}} (omin);
\draw[eqfirst] (rponp) -- node[rt,above=2pt]{\fpref{prop:r-onp}} (onp);
\draw[triv]  (onp) -- (cronp);
\draw[eqfirst] (cronp) -- node[rt,above=2pt]{\fpref{prop:soma}} (soma);
\draw[triv]  (cronp) -- (bponp);
\draw[triv]  (bponp) -- (bpponp);
\draw[eqknown] (bpponp) -- node[rt,below=6pt]{\cite{HVW26}} (oma);
\draw[eqfirst] (bpponp) -- node[rt,left=2pt]{\fpref{prop:oma-r}} (crponp);
\draw[triv]  (onp) -- (Ponp);
\draw[triv]  (bponp) -- (Bonp);
\draw[triv]  (soma) -- (Pso);
\draw[triv]  (oma) -- (Ppro);
\draw[known] (omin) -- node[rt,below,pos=0.5]{\cite{HV26b}} (otp);
\draw[first] (Bprouh) -- node[rt,right]{\ftref{th:prouh}} (omin);
\draw[first,draw=prmagreen] (Bprouh) -- node[rt,above,pos=0.3]{\ftref{th:prouh}} (Pprma);
\draw[triv]  (Ponp) -- (Zonp);
\draw[triv]  (Zonp) -- (Bonp);
\draw[triv]  (Ponp) -- (Pso);
\draw[triv]  (Pso) -- (Bso);
\draw[eqfirst] (Bso) -- node[rt,above=2pt]{\ftref{th:oblivious-ma}} (Bonp);
\draw[first] (Bonp) -- node[rt,left]{\fcref{cor:zero}} (Zpronp);
\draw[triv]  (Zpronp) -- (Bpronp);
\draw[triv]  (Pso.east) .. controls (14.45,4.6) and (14.4,12.4) .. (Ppro.east);
\draw[triv]  (Ppro) -- (Bproma);
\draw[eqfirst] (Bproma) -- node[rt,above=2pt]{\ftref{th:oblivious-ma}} (Bpronp);
\draw[first,draw=prmagreen] (Bproma) -- node[rt,above left=0pt,pos=0.5]{\ftref{th:adaptive-prma}} (Pprma);
\draw[eqfirst] (Zpronp) -- node[rt,below=2pt,sloped,pos=0.55]{\ftref{th:closure}} (Bzpronp);
\draw[triv]  (omacoma) -- (oma);
\draw[first] (omacoma) -- node[rt,above left=0pt,pos=0.45]{\fpref{prop:oma-coma}} (Zpronp);
\draw[triv]  (Bpronp) -- (Bpro2p);
\draw[eqfirst] (Bpro2p) -- node[rt,right=2pt]{\fpref{prop:bpp-o2}} (otp);
\end{tikzpicture}
\caption[Our results]{Our results. The classes are defined in Section~\ref{sec:prelim}, and oracle access to promise
problems is loose (Section~\ref{subsec:loose}). An arrow $\mathcal A\to\mathcal B$ means $\mathcal A\subseteq\mathcal B$.
Thick lines are new.}
\label{fig:main}
\end{figure}
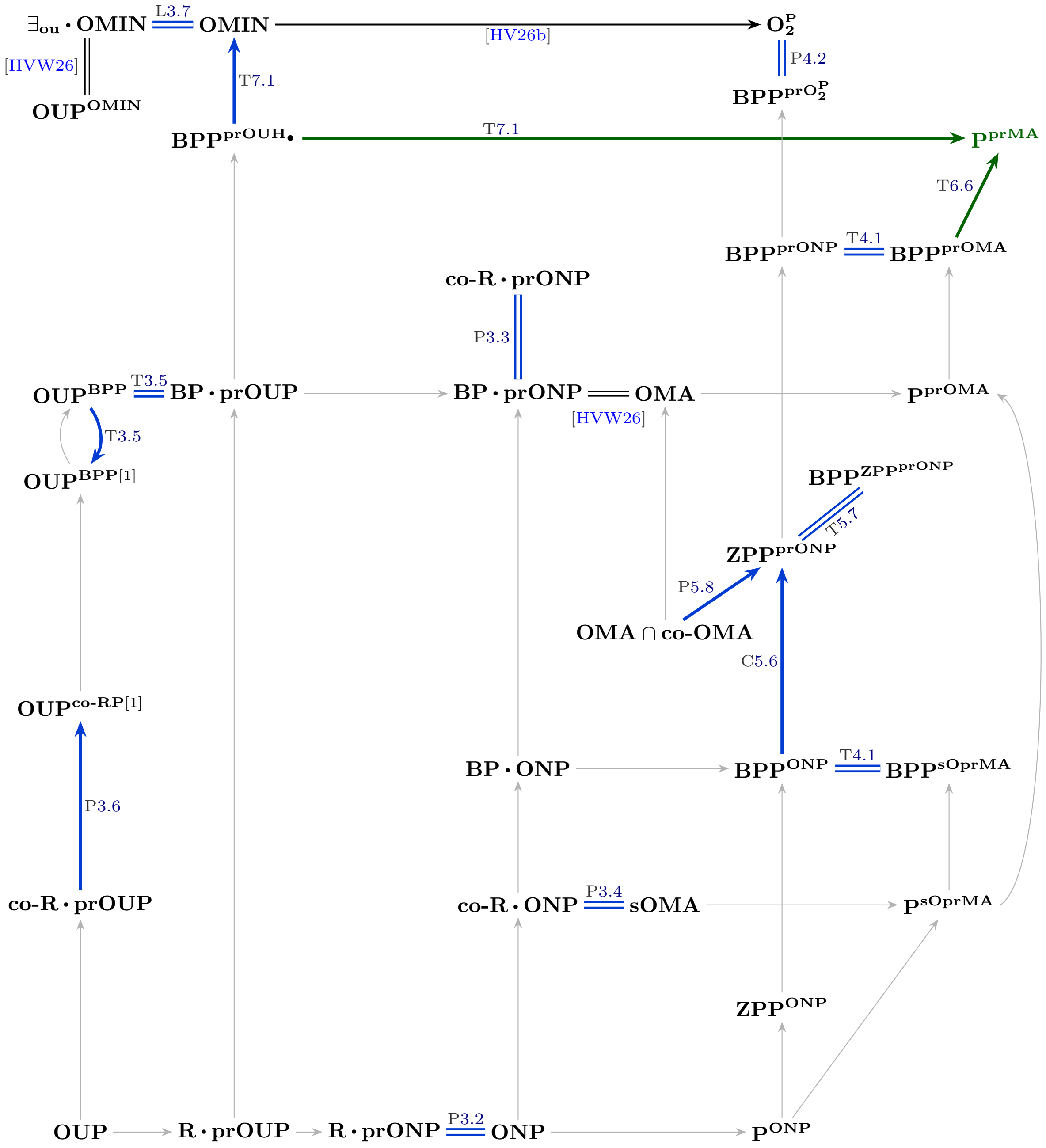

Randomized computations can also be considered input-oblivious (cf.\ Adleman's theorem
$\BPP\subseteq\Ppoly$~\cite[Theorem~7.14]{AB09}); in particular, Goldreich and Meir~\cite{GM15} noticed that $\RP\subseteq\ONP$.
In this paper, we consider randomized computations with additional input-oblivious oracles,
thus extending the line started in~\cite{HVW26}.
All input-oblivious classes in this paper are contained in $\OtP$, and hence in the second
level of the polynomial hierarchy,
so we continue the program of building a map of these classes inside $\OtP$.
We prove containments between such classes and also consider their restricted versions
(randomized dot-operators applied to input-oblivious classes). Figure~\ref{fig:main} shows our results.

Some of the oracles we consider are promise problems rather than languages. By default,
oracle access to promise problems is \emph{loose} throughout the paper
(except in Appendix~\ref{sec:consistent}):
the oracle can give arbitrary answers to queries outside the promise set
(even different answers to the same query on different random strings),
and the computation must be correct for all of them.
Only in Appendix~\ref{sec:consistent} do we also consider \emph{access through a consistent language}~\cite{GS88,BF99}, where these answers are given by one language that does not depend on the random string.

\subsection{Our results}\label{subsec:results}

Our main results are the following three simulations of bounded-error computations with input-oblivious oracles.
\begin{itemize}
\item \emph{From two-sided to zero error.} A bounded-error computation with an oracle in $\ONP$ can be simulated by a zero-error computation with loose access to a promise problem in $\prONP$: \[\BPP^{\ONP}\subseteq\ZPP^{\prONP}\] (Corollary~\ref{cor:zero}). Moreover, the class $\ZPP^{\prONP}$ is closed under bounded-error polynomial-time reductions: $\BPP^{\ZPP^{\prONP}}=\ZPP^{\prONP}$ (Theorem~\ref{th:closure}).
\item \emph{Simulation by a promise Merlin--Arthur oracle.} A bounded-error computation with loose access to a promise problem in $\prONP$ can be simulated deterministically with a promise Merlin--Arthur oracle: $\BPP^{\prONP}\subseteq\P^{\prMA}$ (Theorem~\ref{th:adaptive-prma}). This is a rare example of a nontrivial containment of an input-oblivious class in a class defined without input-oblivious proofs.
\item \emph{Oracles in the loose oblivious unambiguous hierarchy.} Bounded-error computations with oracles in the loose input-oblivious unambiguous hierarchy $\pr\POUH$ of~\cite{Hir26} can be simulated deterministically with a promise Merlin--Arthur oracle, and they are in $\OMIN$: $\BPP^{\pr\POUH}\subseteq\P^{\prMA}\cap\OMIN$ (Theorem~\ref{th:prouh}).
\end{itemize}
We now describe all our results in more detail.

\paragraph{Randomized dot-operators.} The most classical dot-operator $\dexists$
makes an $\NP$ language out of a polynomial-time decidable language of pairs
($\NP=\dexists \P$ consists of the languages $\{x\colon\exists w\ R(x,w)\}$ for
polynomial-time decidable polynomially bounded relations $R$).
Following Zachos and Heller~\cite{ZH86} (see also~\cite{Zac88}) and Sch\"oning~\cite{Sch89}, one can also consider randomized operators, which require
not just a single $w$ but many of them.
For a class of promise problems, the operators $\R$, $\co\R$ and $\BP$ add a
random string of polynomial length to the input and require that, for positive (respectively, negative) inputs, the resulting pair is a positive (respectively, negative) instance of the promise problem with the corresponding probability (see Definition~\ref{def:random-dot} for details).
It is known that $\OMA=\BP\prONP$~\cite{HVW26}.
We show (Section~\ref{sec:dot}) that
\[
 \R\prONP=\R\ONP=\ONP,\qquad \co\R\prONP=\OMA,\qquad \co\R\ONP=\sOMA,
\]
where $\sOMA$, a ``strict'' version of $\OMA$,
is the class of languages in the promise class $\sOprMA$ of~\cite{HV26b}. In this ``strict'' version of $\prOMA$, for every input, even outside the ``yes'' set, and every random string, the oblivious proof is accepted whenever some proof is accepted (see~\cite{HV26b} for its motivation). The equality $\co\R\prONP=\OMA$ is implicit in~\cite{HVW26}.
Thus $\sOMA\subseteq\BP\ONP\subseteq\OMA$. For the input-oblivious version $\OUP$ of $\UP$~\cite{HVW26}, we show (Theorem~\ref{th:oup-bpp} and Proposition~\ref{prop:oup-cor}) that
\[
 \BP\pr\OUP=\OUP^{\BPP}=\OUP^{\BPP[1]},\qquad \co\R\pr\OUP\subseteq\OUP^{\co\RP[1]}.
\]

\paragraph{The class $\OMIN$.} By~\cite{HVW26}, the class $\OMIN$ equals the input-oblivious version $\OLtP$~\cite{HV26a} of the linear ordering class $\LtP$ of Korten and Pitassi~\cite{KP24} and contains $\BPP$ and $\OUP$. We show that $\OMIN$ is closed under the input-oblivious unambiguous dot-operator (Lemma~\ref{lem:ou-omin-closure}), and hence $\OUP^{\OMIN}=\OMIN$ (Theorem~\ref{th:oup-omin}). Consequently, $\OMIN$ also contains $\BP\pr\OUP=\OUP^{\BPP}$ (Corollary~\ref{cor:oup-bpp-omin}). This also gives another proof of the containment $\OUH\subseteq\OMIN$ of~\cite{Hir26}, where $\OUH$ is the input-oblivious unambiguous hierarchy. Then we further strengthen the latter containment.

\paragraph{Oracles in the loose oblivious unambiguous hierarchy.} Hirsch and Sokolov~\cite[Corollary~1]{HS15} showed a refinement of the first part of Toda's theorem~\cite{Tod91}: the closure of the loose unambiguous hierarchy $\pr\PUH$ under the operator $\BP$ equals $\PH$. For the input-oblivious version $\pr\POUH$ of this hierarchy~\cite{Hir26}, we show (Theorem~\ref{th:prouh})
\[
 \BPP^{\pr\POUH}\subseteq\OMIN.
\]
Hence an input-oblivious version $\ONP\subseteq\BPP^{\pr\OUP}$ of the Valiant--Vazirani theorem~\cite[Theorem~17.18]{AB09} would put $\ONP$ into $\OMIN$, which is an open problem~\cite{HV26a,HVW26,HV26b}. Moreover, $\ONP\subseteq\OMIN$ would give $\ZPP^{\ONP}\subseteq\BPP^{\OMIN}=\OMIN$~\cite{HVW26}, whereas it is open whether $\ZPP^{\ONP}\subseteq\OMIN$~\cite{HV26b}.
Theorem~\ref{th:prouh} also gives another proof of $\OUP^{\BPP}\subseteq\OMIN$ (Corollary~\ref{cor:oup-bpp-omin}).

\paragraph{Randomized computations with oblivious Merlin--Arthur oracles.} We show that, in randomized computations, an oracle in $\prOMA$ can be replaced by an oracle in $\prONP$, and an oracle in $\sOprMA$ can be replaced by a language in $\ONP$ (Theorem~\ref{th:oblivious-ma}):
\[
 \BPP^{\sOprMA}=\BPP^{\ONP},\qquad \BPP^{\prOMA}=\BPP^{\prONP}.
\]
For deterministic computations with an $\sOprMA$ oracle, the containment $\P^{\sOprMA}\subseteq\BPP^{\ONP}$ was shown in~\cite{HV26b}.

\paragraph{Oracles in $\prOtP$.} We observe that the containment $\BPP\subseteq\OtP$ of Chakaravarthy and Roy~\cite{CR06} not only relativizes but holds relative to every promise problem: $\BPP^\Pi\subseteq\OtP^\Pi$ for every promise problem $\Pi$. Together with the lowness of $\prOtP$ for $\OtP$~\cite{HVW26},
this gives (Proposition~\ref{prop:bpp-o2} and Corollary~\ref{cor:bppproma-o2})
\[
 \BPP^{\prOtP}=\ZPP^{\prOtP}=\OtP^{\prOtP}=\OtP;\quad\text{in particular,}\quad\BPP^{\prOMA}=\BPP^{\prONP}\subseteq\OtP.
\]
This strengthens the containment $\P^{\prOMA}\subseteq\OtP$ of~\cite{HV26a}.

\paragraph{From two-sided to zero error.} For every language $A\in\Ppoly$, we show $\BPP^{A}\subseteq\ZPP^{A,\prONP}$ (Theorem~\ref{th:small-circuit}). In particular,
\[
 \BPP^{\ONP}\subseteq\ZPP^{\prONP}
\]
(Corollary~\ref{cor:zero}), and hence $\BPP^{\ONP}\subseteq\ZPP^{\NP}$. For comparison, $\BPP^A\subseteq\P^{A,\OMIN}$ for every language $A\in\Ppoly$~\cite{HVW26};
in particular, $\BPP^{\ONP}\subseteq\P^{\ONP,\OMIN}\subseteq\SOUP^{\ONP}$, where $\SOUP$ is the symmetric witness-sharing class of~\cite{HVW26}.
Moreover, the class $\ZPP^{\prONP}$ is closed under bounded-error computations with language oracles: $\BPP^A\subseteq\ZPP^{\prONP}$ for every language $A\in\ZPP^{\prONP}$ (Theorem~\ref{th:closure}),
that is, surprisingly, $\BPP^{\ZPP^{\prONP}}=\ZPP^{\prONP}$. (A word of caution:
for a language $A$, we have $\BPP^{\ZPP^A}=\BPP^A$, but for a promise problem $\Pi$, one cannot just collapse $\BPP^{\ZPP^\Pi}$ to $\BPP^\Pi$ mechanically.
The oracle of $\BPP^{\ZPP^\Pi}$ is a language in $\ZPP^\Pi$, while loose access to $\Pi$ requires the machine
to work for every language consistent with $\Pi$, and we do not know whether some language consistent with $\Pi$ is in $\ZPP^\Pi$. Counterintuitively,
$\ZPP^\Pi$ cannot serve as a replacement for $\Pi$, and we do not know whether $\BPP^{\prONP}\subseteq\ZPP^{\prONP}$.)
Also, $\OMA\cap\co\OMA\subseteq\ZPP^{\prONP}$ (Proposition~\ref{prop:oma-coma}).

\paragraph{Simulation by a promise Merlin--Arthur oracle.} We show that $\BPP^{\prONP}\subseteq\P^{\prMA}$ (Theorem~\ref{th:adaptive-prma}); hence, by Theorem~\ref{th:oblivious-ma} and Corollary~\ref{cor:bppproma-o2},
\[
 \BPP^{\prOMA}\subseteq\P^{\prMA},\qquad \BPP^{\prOMA}\subseteq\OtP .
\]
For a language oracle in $\ONP$, a simpler argument gives $\BPP^{\ONP}\subseteq\P^{\prMA}$ (Theorem~\ref{th:ma}) and also an $\FP^{\prMA}$ refinement of every zero-error randomized transducer with an oracle in $\ONP$: $\FZPP^{\ONP}\subseteq\FP^{\prMA}$ (Corollary~\ref{cor:functional}).
We also prove that $\BPP^{\pr\POUH}\subseteq\P^{\prMA}$ (Theorem~\ref{th:prouh}); for the first level $\pr\OUP\subseteq\prONP$ of this hierarchy, this follows from Theorem~\ref{th:adaptive-prma}.

\paragraph{Access through a consistent language.} Another definition of bounded-error computations with promise oracles, used by Buhrman and Fortnow~\cite{BF99}, fixes the oracle: the machine must have bounded error with every language consistent with the promise problem, separately. This requirement is weaker, so upper bounds for it are stronger, and we do not know whether the two definitions give the same classes in general. In Appendix~\ref{sec:consistent}, we show that our results hold also for this definition, except Theorem~\ref{th:adaptive-prma}, which we show for it only for machines that make their queries nonadaptively (Proposition~\ref{prop:consistent-prma}) and, by Theorem~\ref{th:prouh}, for oracles in $\pr\OUP$ (Remark~\ref{rem:consistent-prouh}). For oracles in $\prOtP$ and in $\sOprMA$, the two definitions give the same classes, namely, $\OtP$ and $\BPP^{\ONP}$ (Corollary~\ref{cor:same}). For $\prOtP$, this needs a new proof (Theorem~\ref{th:consistent-o2}): the lowness of $\prOtP$ for $\OtP$ gives only the containment for loose access.

\subsection{Our methods}\label{subsec:methods}

\paragraph{Common random strings.} Adleman's argument (see~\cite[Theorem~7.14]{AB09}) finds a list of random strings that works for all inputs of the same length. Goldreich and Meir~\cite[Claim~2.2]{GM15} used it to show $\RP\subseteq\ONP$; we use it for $\R\prONP\subseteq\ONP$ and for the oblivious witnesses of the promise problems in our simulations.

\paragraph{From two-sided to zero error.} Our proof of $\BPP^{A}\subseteq\ZPP^{A,\prONP}$ for $A\in\Ppoly$ combines three ideas. First, a sample of the queries of a few runs of the machine, labeled with their answers, determines circuits for the oracle that are good enough for this input: by a union bound over the candidates, every candidate circuit of a given size that agrees with the sample works almost as well as the oracle.
Second, a list of random shifts of a random string, as in Lautemann's proof of the Sipser--G\'acs theorem (see~\cite[Theorem~7.15]{AB09}), certifies the correct answer, and a promise problem refutes the wrong one. Buhrman and Fortnow~\cite{BF99} used a promise oracle in a similar way to show $\BPP\subseteq\RP^{\prRP}$. Third, the oblivious witness of this promise problem is a circuit for the oracle together with a common list of random strings, again by Adleman's argument.

\paragraph{Simulation by a promise Merlin--Arthur oracle.} A $\prMA$ oracle can estimate, by prefix search, the maximum acceptance probability of a circuit over all its inputs and find an input that nearly attains it. We use it to repair the answers of a simulated oracle step by step: at each step, a new candidate oblivious witness corrects the first wrong answer on most random strings. For a promise oracle, we answer each query by the disjunction of a list of candidate witnesses, which never accepts a promised negative query. One optimization over lists of candidates finds a list that, on most random strings, accepts every query accepted by the oblivious witness: otherwise, exchanging a member of the list for the oblivious witness would improve the list. The simulation then needs the same set of good random strings for all answers outside the promise.

\paragraph{The loose oblivious unambiguous hierarchy.} For Theorem~\ref{th:prouh}, we combine the $\FP^{\NP}$ generator of oblivious advice of~\cite[Theorem~5.1]{Hir26} with the covering lists of Lemma~\ref{lem:cover}. For a deterministic machine with loose access to a problem in $\pr\POUH$, that generator, which follows the strategy of Hartmanis and Hemachandra~\cite[Theorem~2.1]{HH90}, maintains sets of candidate oblivious witnesses for every level and every query length. It looks for an input on which two runs with these candidates give different outputs, traces a wrong answer in one of the runs down the levels to a missing correct witness, and adds this witness. Since the witnesses are oblivious and unique, the number of rounds is bounded by the number of pairs of a level and a query length. For a randomized machine, a disagreement is an input on which two families of candidates give different acceptance probabilities, and a wrong answer occurs only on some random strings. Therefore, we trace a random query of a random run down the levels. At every level, one list of candidate witnesses, found by Lemma~\ref{lem:cover}, accepts this query whenever its answer is wrong and negative, except with small probability; we add all the candidates on these lists. If no missing correct witness is added, then a wrong answer passes from each level to the next with probability decreasing by at most a polynomial factor, which is impossible, since there are constantly many levels and the answers at the lowest level are never wrong. All inputs of a given length are treated at once. For the containment in $\OMIN$, the $\prMA$ oracle is replaced by a language in $\LtP$ consistent with it, as in~\cite{HV26a,HV26b}; then the candidates are determined by the length, and their tally encoding is in $\OMIN$.

\paragraph{Symmetric alternation.} Russell and Sundaram~\cite{RS98} and Canetti~\cite{Can96} showed $\BPP\subseteq\StP$, and Chakaravarthy and Roy~\cite{CR06} showed $\BPP\subseteq\OtP$. In our proof of $\BPP^\Pi\subseteq\OtP^\Pi$, each player submits a list of shifts of random strings, as in Lautemann's proof, and the majority is taken over the sums of the shifts of the two players; since the forcing random strings do not depend on the answers to the queries outside the promise set, the list of the honest player works for all of them. For access through a consistent language (Theorem~\ref{th:consistent-o2}), each player also submits a pair of candidate irrefutable certificates of the oracle for every length of the queries, and a query is answered positively if the yes-certificate of one of the players is accepted together with the no-certificates of both players. This is how the queries are answered in the proofs of $\P^{\prOtP}\subseteq\OtP$~\cite[Theorem~4.3]{HV26a} and of $\OtP^{\prOtP}=\OtP$~\cite[Theorem~4.6]{HVW26}. If one of the players is honest, then all queries in the promise set are answered correctly. The answers are given by one language, determined by the certificates of the two players and independent of the random string; therefore, it suffices that the computation is correct for every language consistent with the oracle separately.

\paragraph{Unambiguous quantification over minima.} To show that $\OMIN$ is closed under the input-oblivious unambiguous dot-operator, we combine the given order with an order on the pairs of an input and a witness, as in the proof that $\OMIN=\OLtP$ in~\cite{HVW26}: the minimum of the combined order contains the minimum of the given order and an accepted pair, and by unambiguity the witness in this pair is the oblivious witness.

\subsection{Organization}\label{subsec:organization}

Section~\ref{sec:prelim} contains definitions. Section~\ref{sec:dot} contains the results on randomized operators and the closure of $\OMIN$ under unambiguous oracle computations. Section~\ref{sec:ma} contains the simulations of oblivious Merlin--Arthur oracles and the results on $\OtP$. Section~\ref{sec:zero} turns two-sided error into zero error and contains the closure properties of $\ZPP^{\prONP}$, and Section~\ref{sec:prma} contains the simulations by a promise Merlin--Arthur oracle. Section~\ref{sec:prouh} considers oracles in the loose oblivious unambiguous hierarchy. Appendix~\ref{sec:consistent}, which is an integral part of the paper, considers access through a consistent language.

\section{Preliminaries}\label{sec:prelim}

All machines run in polynomial time unless stated otherwise, and $n$ denotes the length of the input. Every witness, proof, certificate, random string or advice string considered for inputs of length $n$ has one fixed length that is polynomial in $n$, so that all quantifiers range over strings of a fixed length. Pairs $(x,y)$ with $|y|=p(|x|)$ for a fixed polynomial $p$ are encoded so that the length of the encoding depends only on $|x|$ and determines $|x|$; malformed encodings are rejected. We write $\bit^n$ for the set of strings of length $n$ and $L(x)\in\bit$ for the membership bit of $x$ in a language $L$.

\subsection{Promise problems and loose access}\label{subsec:loose}

A \emph{promise problem}~\cite{ESY84} is a pair $\Pi=(\Pi_\YES,\Pi_\NO)$ of disjoint sets of strings; a language $L$ is identified with $(L,\overline L)$. For a class $\mathcal C$ defined by machines, $\pr\mathcal C$ denotes the corresponding class of promise problems, where all requirements are imposed only on the inputs in $\Pi_\YES\cup\Pi_\NO$; conversely, the class of languages of a class of promise problems consists of the languages $L$ with $(L,\overline L)$ in it. A language $O$ is \emph{consistent} with $\Pi$ (a \emph{solution} of $\Pi$ in the terminology of Grollmann and Selman~\cite{GS88}) if $\Pi_\YES\subseteq O$ and $O\cap\Pi_\NO=\emptyset$.

Oracle access to a promise problem $\Pi$ is \emph{loose}: queries in $\Pi_\YES\cup\Pi_\NO$ are answered correctly, every other query receives an arbitrary answer, and the computation must satisfy the requirements of its class for all possible answers. This mode of access was introduced by Cai, Hemachandra, and Vysko\v{c}~\cite[Definition~5.8]{CHV92} as \emph{arbitrary failure access}, it is the mode used by Chakaravarthy and Roy~\cite{CR11}, and the term \emph{loose} is from~\cite{HS15}. A deterministic oracle machine can store the answers it has received and never repeat a query; then every sequence of answers is given by a language consistent with $\Pi$. Therefore, for deterministic machines, loose access is equivalent to \emph{access through a consistent language}, that is, through an arbitrary language consistent with $\Pi$, as in~\cite{GS88} and Buhrman and Fortnow~\cite{BF99} (see~\cite[Section~2.1]{HV26a} for a detailed comparison). We assume that oracle machines never repeat a query on one computation path.

\begin{definition}\label{def:det}
Let $\Pi$ be a promise problem. A language $L$ is in $\P^{\Pi}$ if there is a deterministic polynomial-time oracle machine $M$ such that $M^O$ decides $L$ for every language $O$ consistent with $\Pi$. It is in $\P^{\Pi}_\parallel$ if, moreover, $M$ computes all its queries before it receives the answers. A function $f$ is in $\FP^\Pi$ if there is a deterministic polynomial-time oracle transducer $M$ such that $M^O(x)=f(x)$ for every $x$ and every language $O$ consistent with $\Pi$. For a class $\mathcal C$ of promise problems, $\P^{\mathcal C}=\bigcup_{\Pi\in\mathcal C}\P^\Pi$, and similarly for the other classes.
\end{definition}

For a probabilistic oracle machine $M$ that uses $\ell(n)$ random bits on inputs of length $n$, we write $M^O(x;h)$ for its output on input $x$ with random string $h\in\bit^{\ell(|x|)}$ and oracle $O$. For a fixed random string, the computation is deterministic, so the following definition, which follows~\cite[Definition~3]{HS15}, uses consistent languages. For an input $x$, a promise problem $\Pi$, and a value $b$, let
\[
 G^\Pi_{M,b}(x)=\{h\in\bit^{\ell(|x|)}:M^O(x;h)=b\text{ for every language }O\text{ consistent with }\Pi\}
\]
be the set of random strings that \emph{force} the output $b$.

\begin{definition}[cf.~{\cite[Definition~3]{HS15}}]\label{def:rand}
Let $\Pi$ be a promise problem and $L$ a language.
\begin{itemize}
\item $L\in\BPP^\Pi$ if there is a probabilistic polynomial-time oracle machine $M$ such that $|G^\Pi_{M,L(x)}(x)|\ge\frac34\,2^{\ell(|x|)}$ for every $x$.
\item $L\in\ZPP^\Pi$ if there is a probabilistic polynomial-time oracle machine $M$ with outputs in $\{0,1,\dontknow\}$ such that, for every $x$, $M^O(x;h)\in\{L(x),\dontknow\}$ for every random string $h$ and every language $O$ consistent with $\Pi$, and $|G^\Pi_{M,L(x)}(x)|\ge\frac12\,2^{\ell(|x|)}$.
\end{itemize}
\end{definition}

For a language oracle, these are the usual classes $\BPP^A$ and $\ZPP^A$. The success probabilities are amplified as usual (see~\cite[Theorem~7.10]{AB09}): a majority, or the first answer different from~$\dontknow$, of independent runs is forced to be correct whenever more than half, or one, of the runs use forcing random strings. Also, $\pr\BPP$ is the class of promise problems $\Pi$ with a probabilistic polynomial-time algorithm that answers correctly with probability at least $3/4$ on every $x\in\Pi_\YES\cup\Pi_\NO$.

For a probabilistic machine, the language consistent with $\Pi$ that gives the answers may depend on the random string, as noted already in~\cite[Remark~2]{HS15}; Definition~\ref{def:rand} requires a common set of forcing random strings for all such languages. Appendix~\ref{sec:consistent} considers access through a consistent language, where the language is fixed before the random string.

For promise problems $\Pi_1,\ldots,\Pi_r$, let $\Pi_1\oplus\dots\oplus\Pi_r$ be the promise problem with yes-instances $(i,q)$ for $q\in(\Pi_i)_\YES$ and no-instances $(i,q)$ for $q\in(\Pi_i)_\NO$, where $i$ is written with a fixed number of bits. A language consistent with it yields, by restriction, languages consistent with each $\Pi_i$. Hence several oracles of a computation can be combined into one; for example, $\ZPP^{A,\Pi}$ denotes the class $\ZPP^{(A,\overline A)\oplus\Pi}$.

\paragraph{Zero-error transducers.} Let $A$ be a language. A \emph{zero-error transducer} with oracle $A$ is a probabilistic polynomial-time oracle transducer $M$ with outputs in $\bit^*\cup\{\dontknow\}$ such that, for every input $x$, $M^A(x;h)\ne\dontknow$ for at least half of the random strings $h$. A function $f$ is in $\FZPP^A$ if it is computed by a zero-error transducer $M$ with oracle $A$ in the sense that $M^A(x;h)\in\{f(x),\dontknow\}$ for every $x$ and $h$. A deterministic polynomial-time oracle transducer $N$ with an oracle $\Pi$ is a \emph{refinement} of $M$ if, for every $x$ and every language $O$ consistent with $\Pi$, there is a random string $h$ with $N^O(x)=M^A(x;h)\ne\dontknow$.

\subsection{Input-oblivious classes}\label{subsec:classes}

\begin{definition}[$\ONP$~\cite{FSW09}, $\prONP$~\cite{HVW26}; $\OUP$~\cite{HVW26}, $\pr\OUP$~\cite{Hir26}]\label{def:onp}
A promise problem $\Pi$ is in $\prONP$ if there are a polynomial-time predicate $V$ and strings $w_n$ of polynomial length such that, for every $x\in\bit^n$,
\begin{align*}
 x\in\Pi_\YES&\Rightarrow V(x,w_n)=1,\\
 x\in\Pi_\NO&\Rightarrow\forall w\ \ V(x,w)=0.
\end{align*}
It is in $\pr\OUP$ if, in addition, $V(x,w)=0$ for every $x\in\Pi_\YES\cap\bit^n$ and every $w\ne w_n$. We call $w_n$ the \emph{oblivious witnesses}. The classes $\ONP$ and $\OUP$ are the corresponding classes of languages.
\end{definition}

For an oracle $\Gamma$, the classes $\ONP^\Gamma$ and $\OUP^\Gamma$ are defined by polynomial-time oracle predicates $V^\Gamma$; with loose access, the oblivious witness must be accepted, and all other witnesses must be rejected, as required, for every language consistent with $\Gamma$. A language in $\ONP$ is decided by a polynomial-time predicate with advice $w_n$ (namely, $V(x,w_{|x|})$), so $\ONP\subseteq\Ppoly$. Moreover, every problem in $\prONP$ is consistent with the language $\{x:\exists w\ V(x,w)=1\}\in\NP$ and with the language $\{x:V(x,w_{|x|})=1\}\in\Ppoly$.

\begin{definition}[$\prMA$, $\prOMA$~\cite{FSW09,HVW26}; $\sOprMA$~\cite{HV26b}]\label{def:oma}
A promise problem $\Pi$ is in $\prMA$ if there are a polynomial $s$ and a polynomial-time predicate $V$ such that for every $x$, with $y,r$ ranging over $\bit^{s(|x|)}$,
\begin{align*}
 x\in\Pi_\YES&\Rightarrow\exists y\ \ \Pr_r[V(x,y,r)=1]\ge3/4,\\
 x\in\Pi_\NO&\Rightarrow\forall y\ \ \Pr_r[V(x,y,r)=1]\le1/4.
\end{align*}
For the input-oblivious versions, there are, in addition, strings $y_n\in\bit^{s(n)}$, the \emph{oblivious proofs}, and we consider the following conditions on $x\in\bit^n$, with $y,r$ ranging over $\bit^{s(n)}$:
\begin{align*}
 &x\in\Pi_\YES\ \Rightarrow\ \forall r\ \ V(x,y_n,r)=1,\tag{OMA1}\label{cond:OMA1}\\
 &x\in\Pi_\NO\ \Rightarrow\ \forall y\ \ \Pr_r[V(x,y,r)=1]<1/4,\tag{OMA2}\label{cond:OMA2}\\
 &\forall y\ \forall r\ \ \bigl(V(x,y,r)=1\Rightarrow V(x,y_n,r)=1\bigr).\tag{OMA4}\label{cond:OMA4}
\end{align*}
$\Pi\in\prOMA$ if \eqref{cond:OMA1} and \eqref{cond:OMA2} hold for every $n$ and every $x\in\bit^n$, and $\Pi\in\sOprMA$ if, in addition, \eqref{cond:OMA4} holds. (Proofs and random strings may also have different lengths; padding makes them equal.) The classes $\MA$, $\OMA$ and $\sOMA$ are the classes of languages in $\prMA$, $\prOMA$ and $\sOprMA$, respectively.
\end{definition}

We keep the label \eqref{cond:OMA4} of~\cite{HV26b}, where the intermediate condition (OMA3) defines the class $\OprMA$ of~\cite{HVW26}; we do not use $\OprMA$. Perfect completeness and soundness $1/4$ are without loss of generality for $\prMA$~\cite{ZF87}, and $\prOMA$ is defined with perfect completeness~\cite{HVW26}. Clearly, $\sOprMA\subseteq\prOMA\subseteq\prMA$ and $\prONP\subseteq\prOMA$ (use a verifier without random bits). Every language $K\in\ONP$ is a problem in $\sOprMA$: for an $\ONP$ verifier $V$ of $K$, a proof $y$ with $V(x,y)=1$ certifies $x\in K$, so $V(x,y_{|x|})=1$. Condition~\eqref{cond:OMA4} says that the oblivious proof dominates every other proof on every input and every random string.

\begin{definition}[$\OtP$~\cite{CR06}, $\prOtP$~\cite{HVW26}; $\StP$~\cite{Can96,RS98}]\label{def:o2}
A promise problem $\Pi$ is in $\prOtP$ if there are a polynomial-time predicate $V$ and strings $y_n,z_n$ of polynomial length such that, for every $x\in\bit^n$, with $y,z$ ranging over strings of these lengths,
\begin{align*}
 x\in\Pi_\YES&\Rightarrow\forall z\ \ V(x,y_n,z)=1,\\
 x\in\Pi_\NO&\Rightarrow\forall y\ \ V(x,y,z_n)=0.
\end{align*}
The strings $y_n$ and $z_n$ are \emph{irrefutable certificates}. If they may depend on $x$, we obtain $\prStP$. The classes $\OtP$ and $\StP$ are the corresponding classes of languages.
\end{definition}

\begin{definition}[$\OMIN$~\cite{HVW26}]\label{def:omin}
A language $L$ is in $\OMIN$ if there are a polynomial $p$, a predicate $U(1^n,u,v)$ computable in time polynomial in $n$ such that the relation $u\prec_n v\Leftrightarrow U(1^n,u,v)=1$ is a strict linear order on $\bit^{p(n)}$ for every $n$, and a polynomial-time \emph{decoder} $D$ such that $L(x)=D(x,\mu_{|x|})$ for every $x$, where $\mu_n=\min\prec_n$.
\end{definition}

By~\cite[Theorem~3.4]{HVW26}, $\OMIN$ coincides with the class $\OLtP$ of~\cite{HV26a}, the input-oblivious version of the class $\LtP$ of Korten and Pitassi~\cite{KP24}. We also use $\OMIN\subseteq\OtP$~\cite{HV26b}: if $L\in\OMIN$ via $(p,\prec_n,D)$, then $V(x,y,z)=D(x,\min_{\prec_n}\{y,z\})$ has the irrefutable certificates $y_n=z_n=\mu_n$.

\subsection{Operators}\label{subsec:operators}

\begin{definition}[{dot-operators~\cite[Definition~2.8]{HVW26}; see also~\cite[Definition~2.3]{Hir26}}]\label{def:dot}
Let $\mathcal C$ be a class of promise problems. A language $L$ is in $\douexists\mathcal C$ if there are $\Pi\in\mathcal C$, a polynomial $p$, and strings $w_n\in\bit^{p(n)}$ such that for every $x\in\bit^n$: if $x\in L$, then $(x,w_n)\in\Pi_\YES$ and $(x,w)\in\Pi_\NO$ for every $w\ne w_n$; if $x\notin L$, then $(x,w)\in\Pi_\NO$ for every $w$.
\end{definition}

\begin{definition}[randomized dot-operators]\label{def:random-dot}
Let $\mathcal C$ be a class of promise problems, and let $Q\in\{\R,\co\R,\BP\}$. A language $L$ is in $Q\mathcal C$ if there are $\Pi\in\mathcal C$ and a polynomial $p$ such that, for $r$ uniformly distributed in $\bit^{p(|x|)}$,
\begin{align*}
 x\in L&\Rightarrow\Pr_r[(x,r)\in\Pi_\YES]\ge a_Q,\\
 x\notin L&\Rightarrow\Pr_r[(x,r)\in\Pi_\NO]\ge b_Q,
\end{align*}
where $(a_Q,b_Q)$ is $(3/4,1)$ for $Q=\R$, $(1,3/4)$ for $Q=\co\R$, and $(3/4,3/4)$ for $Q=\BP$.
\end{definition}

The operator $\BP$ for promise classes is defined in~\cite[Definition~2.8]{HVW26}; for classes of languages, it goes back to Sch\"oning~\cite{Sch89}. We allow $p=0$, identifying $(x,\varepsilon)$ with $x$; then $\mathcal C\subseteq Q\mathcal C$ for the classes considered here. Note that $\co\R\mathcal C$ denotes the operator $\co\R$ applied to $\mathcal C$, not the class of complements of the languages in $\R\mathcal C$; for example, $\R\P=\RP$ and $\co\R\P=\co\RP$. In general, $\co(\R\mathcal C)=\co\R\co\mathcal C$ and $\co(\BP\mathcal C)=\BP\co\mathcal C$, where $\co\mathcal C$ consists of the problems $(\Pi_\NO,\Pi_\YES)$ for $\Pi\in\mathcal C$.

\section{Randomized operators over \texorpdfstring{$\ONP$}{ONP} and \texorpdfstring{$\OUP$}{OUP}}\label{sec:dot}

\subsection{Operators over \texorpdfstring{$\ONP$}{ONP}}\label{subsec:dot-onp}

We first sample oblivious Merlin--Arthur problems with problems in $\prONP$. Part~(\ref{sample:strict}) of the following lemma is the first step of the proof of~\cite[Lemma~4.1]{HV26b}, and part~(\ref{sample:promise}) is the construction in the proof of~\cite[Lemma~6.7]{HVW26}.

\begin{lemma}\label{lem:sample}
\begin{enumerate}
\item\label{sample:strict} For every $\Pi\in\sOprMA$, there are a language $K\in\ONP$ and a polynomial $p$ such that, for every $x$ and $r$ ranging over $\bit^{p(|x|)}$, if $x\in\Pi_\YES$, then $(x,r)\in K$ for every $r$, and if $x\in\Pi_\NO$, then $\Pr_r[(x,r)\in K]<1/4$.
\item\label{sample:promise} For every $\Pi\in\prOMA$, there are a promise problem $\Gamma\in\prONP$ and a polynomial $p$ such that, for every $x$ and $r$ ranging over $\bit^{p(|x|)}$, if $x\in\Pi_\YES$, then $(x,r)\in\Gamma_\YES$ for every $r$, and if $x\in\Pi_\NO$, then $\Pr_r[(x,r)\in\Gamma_\NO]\ge15/16$.
\end{enumerate}
\end{lemma}
\begin{proof}
Let $V$ and $y_n$ be a verifier and oblivious proofs for $\Pi$, with $y,r\in\bit^{s(n)}$.

(\ref{sample:strict}) Let $K=\{(x,r):\exists y\ V(x,y,r)=1\}$ and $p=s$. By~\eqref{cond:OMA4}, $(x,r)\in K$ if and only if $V(x,y_{|x|},r)=1$; hence $y_{|x|}$ is an oblivious witness and $K\in\ONP$. If $x\in\Pi_\YES$, then $(x,r)\in K$ for every $r$ by~\eqref{cond:OMA1}. If $x\in\Pi_\NO$, then $\Pr_r[(x,r)\in K]=\Pr_r[V(x,y_{|x|},r)=1]<1/4$ by~\eqref{cond:OMA2}.

(\ref{sample:promise}) Let $t=s(n)+2$ and $p=ts$. For $\bar r=(r_1,\ldots,r_t)$, let $U(x,\bar r,y)=\bigwedge_{i=1}^tV(x,y,r_i)$, and let
\[
 \Gamma_\YES=\{(x,\bar r):U(x,\bar r,y_{|x|})=1\},\qquad
 \Gamma_\NO=\{(x,\bar r):\forall y\ U(x,\bar r,y)=0\}.
\]
These sets are disjoint, and $\Gamma\in\prONP$ with the verifier $U$ and the oblivious witnesses $y_n$. If $x\in\Pi_\YES$, then $(x,\bar r)\in\Gamma_\YES$ for every $\bar r$ by~\eqref{cond:OMA1}. If $x\in\Pi_\NO$, then, by~\eqref{cond:OMA2} and the union bound over $y$, $\Pr_{\bar r}[(x,\bar r)\notin\Gamma_\NO]\le2^{s(n)}4^{-t}=1/16$.
\end{proof}

\begin{proposition}\label{prop:r-onp}
$\R\prONP=\R\ONP=\ONP$. Consequently, $\co\R\pr\,\co\ONP=\co\R\co\ONP=\co\ONP$.
\end{proposition}
\begin{proof}
Clearly, $\ONP\subseteq\R\ONP\subseteq\R\prONP$. Let $L\in\R\prONP$ via $\Pi\in\prONP$ and a polynomial $p$, and let $V$ and $w_N$ be a verifier and oblivious witnesses for $\Pi$. Fix $n$, and let $N$ be the length of the pairs $(x,r)$ for $x\in\bit^n$. For a fixed $x\in L\cap\bit^n$ and independent uniformly distributed $r_1,\ldots,r_{n+1}\in\bit^{p(n)}$, the probability that $(x,r_i)\notin\Pi_\YES$ for all $i$ is at most $4^{-(n+1)}$. Since there are at most $2^n$ such inputs $x$, there is a list $R_n=(r_1,\ldots,r_{n+1})$ such that, for every $x\in L\cap\bit^n$, $(x,r_i)\in\Pi_\YES$ for some $i$. A new verifier accepts $x$ with a witness $(R,w)$, where $R=(r_1,\ldots,r_{n+1})$, if $V((x,r_i),w)=1$ for some $i$. It accepts every $x\in L\cap\bit^n$ with the witness $(R_n,w_N)$. If $x\notin L$, then $(x,r)\in\Pi_\NO$ for every $r$, so it rejects $x$ with every witness. Thus $L\in\ONP$. The second statement follows by taking complements, since $\co(\R\mathcal C)=\co\R\co\mathcal C$.
\end{proof}

\begin{proposition}\label{prop:oma-r}
$\OMA=\co\R\prONP$. Consequently, $\co\OMA=\R\pr\,\co\ONP$.
\end{proposition}
\begin{proof}
The containment $\OMA\subseteq\co\R\prONP$ is Lemma~\ref{lem:sample}(\ref{sample:promise}) applied to $(L,\overline L)$ for $L\in\OMA$. Conversely, let $L\in\co\R\prONP$ via $\Pi\in\prONP$ and a polynomial $p$, and let $U$ and $w_N$ be a verifier and oblivious witnesses for $\Pi$. For $x\in\bit^n$, let $N$ be the length of the pairs $(x,r)$, and let $V(x,y,r_1r_2)=U((x,r_1),y)\land U((x,r_2),y)$ for $r_1,r_2\in\bit^{p(n)}$. If $x\in L$, then $(x,r)\in\Pi_\YES$ for every $r$, so $V(x,w_N,r_1r_2)=1$ for all $r_1,r_2$. If $x\notin L$, then for every $y$, $V(x,y,r_1r_2)=1$ only if neither $(x,r_1)$ nor $(x,r_2)$ belongs to $\Pi_\NO$, which happens with probability at most $1/16$. Thus $L\in\OMA$ with the oblivious proofs $w_N$. The second statement follows by taking complements.
\end{proof}

Proposition~\ref{prop:oma-r} is implicit in~\cite[Lemma~6.7]{HVW26}: the promise problem constructed in its proof of $\OMA\subseteq\BP\prONP$ contains every pair $(x,\bar r)$ with $x\in L$, and $\co\R\prONP\subseteq\BP\prONP=\OMA$ by its statement. Together with $\OMA=\BP\prONP$, we get $\co\R\prONP=\BP\prONP=\OMA$.

\begin{proposition}\label{prop:soma}
$\sOMA=\co\R\ONP$. Explicitly, a language $L$ is in $\sOMA$ if and only if there are a language $K\in\ONP$ and a polynomial $p$ such that, for every $x$, if $x\in L$, then $(x,r)\in K$ for every $r\in\bit^{p(|x|)}$, and if $x\notin L$, then $\Pr_r[(x,r)\in K]\le1/4$.
\end{proposition}
\begin{proof}
The containment $\sOMA\subseteq\co\R\ONP$ is Lemma~\ref{lem:sample}(\ref{sample:strict}) applied to $(L,\overline L)$ for $L\in\sOMA$. Conversely, let $K$ and $p$ be as in the statement, and let $U$ and $w_N$ be a verifier and oblivious witnesses for $K$. For $x\in\bit^n$, let $N$ be the length of the pairs $(x,r)$, and let $V(x,y,r_1r_2)=U((x,r_1),y)\land U((x,r_2),y)$ for $r_1,r_2\in\bit^{p(n)}$. Since $(x,r)\in K$ if and only if $U((x,r),w_N)=1$, we have $V(x,y,r_1r_2)=1\Rightarrow V(x,w_N,r_1r_2)=1$ for every $x$, which is~\eqref{cond:OMA4}. If $x\in L$, then $V(x,w_N,r_1r_2)=1$ for all $r_1,r_2$. If $x\notin L$, then $\Pr_{r_1,r_2}[V(x,y,r_1r_2)=1]\le\Pr_{r_1,r_2}[(x,r_1),(x,r_2)\in K]\le1/16$ for every $y$. Thus $(L,\overline L)\in\sOprMA$ with the oblivious proofs $w_N$.
\end{proof}

Consequently, $\sOMA\subseteq\BP\ONP\subseteq\BP\prONP=\OMA$. Note that $\co\R\ONP=\sOMA$, while the class $\co(\R\ONP)$ of complements of languages in $\R\ONP$ is $\co\ONP$ by Proposition~\ref{prop:r-onp}.

\subsection{Operators over \texorpdfstring{$\OUP$}{OUP}}\label{subsec:dot-oup}

For unambiguous computations, we write $\OUP^{\mathcal D[1]}$ for the class of languages accepted by $\OUP$ verifiers that make at most one query to a language in $\mathcal D$ for every input and witness.

\begin{theorem}\label{th:oup-bpp}
$\OUP^{\BPP}=\OUP^{\BPP[1]}=\BP\pr\OUP$. Consequently, $\OUP^{\BPP}\subseteq\OMA$.
\end{theorem}
\begin{proof}
\emph{$\OUP^{\BPP}\subseteq\BP\pr\OUP$.} Let $L\in\OUP^A$ for a language $A\in\BPP$, let $V^A$ and $w_n$ be an oracle verifier and oblivious unambiguous witnesses for $L$, and let $q(n)$ bound the lengths of the queries of $V$ on inputs of length $n$. Amplify a bounded-error algorithm for $A$ so that, on inputs of length at most $q(n)$, it uses $p(n)\ge n$ random bits and errs with probability at most $2^{-q(n)-3}$. For a random string $r\in\bit^{p(n)}$, let $A_r$ be the language of strings of length at most $q(n)$ accepted by this algorithm with $r$. Then $\Pr_r[A_r\ne A\cap\bit^{\le q(n)}]\le2^{q(n)+1}2^{-q(n)-3}=1/4$; call $r$ \emph{good} if $A_r=A\cap\bit^{\le q(n)}$. Let $\Pi$ be the promise problem with
\[
 \Pi_\YES=\{(x,r):x\in L,\ r\text{ is good}\},\qquad \Pi_\NO=\{(x,r):x\notin L,\ r\text{ is good}\}.
\]
It is in $\pr\OUP$: the verifier $V^{A_r}((x,r),w)$ answers the queries of $V$ by running the amplified algorithm with $r$, and for good $r$ it computes $V^A(x,w)$; thus the oblivious unambiguous witnesses $w_n$ work for the promise set. Since good strings have probability at least $3/4$, $L\in\BP\pr\OUP$.

\emph{$\BP\pr\OUP\subseteq\OUP^{\BPP[1]}$.} Let $L\in\BP\pr\OUP$ via $\Pi\in\pr\OUP$ and a polynomial $p$, and let $U$ and $z_N$ be a verifier and oblivious unambiguous witnesses for $\Pi$. For $x\in\bit^n$, let $N$ be the length of the pairs $(x,r)$ and $w_n=z_N$. Let $P(x,w)=\Pr_r[U((x,r),w)=1]$. If $x\in L$, then $(x,r)\in\Pi_\YES$ with probability at least $3/4$, and for such $r$, $U((x,r),w)=1$ if and only if $w=w_n$. Hence $P(x,w_n)\ge3/4$ and $P(x,w)\le1/4$ for $w\ne w_n$. If $x\notin L$, then $(x,r)\in\Pi_\NO$ with probability at least $3/4$, and for such $r$, $U((x,r),w)=0$ for every $w$; hence $P(x,w)\le1/4$ for every $w$. Thus, for every pair $(x,w)$, either $P(x,w)\ge3/4$ or $P(x,w)\le1/4$, and the language $A=\{(x,w):P(x,w)\ge3/4\}$ is in $\BPP$. The $\OUP$ verifier that accepts $(x,w)$ if and only if $(x,w)\in A$ makes one query, and its oblivious unambiguous witnesses are $w_n$. Thus $L\in\OUP^{\BPP[1]}$.

\emph{$\OUP^{\BPP[1]}\subseteq\OUP^{\BPP}$} is immediate. Finally, $\BP\pr\OUP\subseteq\BP\prONP=\OMA$~\cite[Lemma~6.7]{HVW26}.
\end{proof}

\begin{proposition}\label{prop:oup-cor}
$\co\R\pr\OUP\subseteq\OUP^{\co\RP[1]}$ and $\R\pr\OUP\subseteq\ONP$.
\end{proposition}
\begin{proof}
For the first containment, follow the second part of the proof of Theorem~\ref{th:oup-bpp}. If $x\in L$, then $(x,r)\in\Pi_\YES$ for every $r$, so $P(x,w_n)=1$ and $P(x,w)=0$ for $w\ne w_n$. If $x\notin L$, then $P(x,w)\le1/4$ for every $w$. Hence the language $\{(x,w):P(x,w)=1\}$ is in $\co\RP$, and one query to it gives an $\OUP$ verifier for $L$ with the oblivious unambiguous witnesses $w_n$. The second containment follows from $\R\pr\OUP\subseteq\R\prONP=\ONP$ (Proposition~\ref{prop:r-onp}).
\end{proof}

\subsection{\texorpdfstring{$\OMIN$}{OMIN} is closed under unambiguous oracle computations}\label{subsec:omin}

By Theorem~\ref{th:oup-bpp}, the class $\BP\pr\OUP=\OUP^{\BPP}$ is contained in $\OMA$. Since $\BPP\subseteq\OMIN$~\cite[Theorem~3.4 and Corollary~6.13]{HVW26}, it is also contained in $\OUP^{\OMIN}$. We now show that $\OUP^{\OMIN}=\OMIN$; hence $\OUP^{\BPP}\subseteq\OMIN\cap\OMA$ (Corollary~\ref{cor:oup-bpp-omin}).

If $\phi:X\to Y$ is injective and $\prec$ is a strict linear order on $Y$, then $a\prec_\phi b\Leftrightarrow\phi(a)\prec\phi(b)$ is a strict linear order on $X$. The lexicographic order on strings is denoted $<_{\mathrm{lex}}$.

\begin{lemma}\label{lem:ou-omin-closure}
$\douexists\OMIN=\OMIN$.
\end{lemma}
\begin{proof}
For ``$\supseteq$'' use the empty witness. Let $L\in\douexists\OMIN$ via a language $R\in\OMIN$, a polynomial $q$, and strings $w_n\in\bit^{q(n)}$: for every $x\in\bit^n$, the set $\{w:(x,w)\in R\}$ is $\{w_n\}$ if $x\in L$ and empty if $x\notin L$. Let $\ell(n)$ be the length of the pairs $(x,w)$ for $x\in\bit^n$, and let $R\in\OMIN$ via $(p,\prec_m,D)$, with minima $\mu_m$.

For input length $n$, we define an order $\prec'_n$ on triples $(a,z,w)\in\bit^{p(\ell(n))}\times\bit^n\times\bit^{q(n)}$. First compare the components $a$ by $\prec_{\ell(n)}$. If they are equal, compare the keys
\[
 \phi_a(z,w)=\bigl(1-D((z,w),a),\,z,\,w\bigr)
\]
lexicographically. For every $a$, the map $\phi_a$ is injective; hence $\prec'_n$ is a strict linear order, and it is decidable in time polynomial in $n$. Let $(a_*,z_*,w_*)$ be its minimum. Then $a_*=\mu_{\ell(n)}$, and $(z_*,w_*)$ minimizes $\phi_{a_*}$.

If $L\cap\bit^n\ne\emptyset$, then $(z,w_n)\in R$ for every $z\in L\cap\bit^n$, that is, $D((z,w_n),a_*)=1$. Hence the minimum has $D((z_*,w_*),a_*)=1$, that is, $(z_*,w_*)\in R$, and $w_*=w_n$ by uniqueness. Therefore $D((x,w_*),a_*)=R(x,w_n)=L(x)$ for every $x\in\bit^n$. If $L\cap\bit^n=\emptyset$, then $(x,w)\notin R$ for all $x\in\bit^n$ and all $w$, so $D((x,w_*),a_*)=0=L(x)$. In both cases, the decoder $E(x,(a,z,w))=D((x,w),a)$ decides $L$ from the minimum of $\prec'_n$. Thus $L\in\OMIN$.
\end{proof}

\begin{theorem}\label{th:oup-omin}
$\OUP^{\OMIN}=\OMIN$.
\end{theorem}
\begin{proof}
By~\cite[Theorem~3.4 and Corollary~4.2]{HVW26} and Lemma~\ref{lem:ou-omin-closure}, $\OUP^{\OMIN}=\douexists\OMIN=\OMIN$.
\end{proof}

The input-oblivious unambiguous hierarchy is $\OUH=\bigcup_k\OUSigmaP{k}$, where $\OUSigmaP{0}=\P$ and $\OUSigmaP{k+1}=\OUP^{\OUSigmaP{k}}$~\cite{Hir26}. By induction on $k$, Theorem~\ref{th:oup-omin} gives $\OUSigmaP{k+1}\subseteq\OUP^{\OMIN}=\OMIN$. This is another proof of the containment $\OUH\subseteq\OMIN$ shown in~\cite{Hir26}: by~\cite[Theorem~4.1]{Hir26}, $\OUH\subseteq\P^{\TALLY\cap\NP}$, and $\P^{\TALLY\cap\NP}\subseteq\P^{\TALLY\cap\LtP}=\OMIN$ by $\NP\subseteq\LtP$~\cite[Theorem~7]{KP24} and~\cite[Theorem~3.3]{HV26b}.

\begin{corollary}\label{cor:oup-bpp-omin}
$\BP\pr\OUP=\OUP^{\BPP}\subseteq\OMIN\cap\OMA$.
\end{corollary}
\begin{proof}
Since $\BPP\subseteq\OMIN$~\cite[Theorem~3.4 and Corollary~6.13]{HVW26}, $\OUP^{\BPP}\subseteq\OUP^{\OMIN}=\OMIN$ by Theorem~\ref{th:oup-omin}. The rest is Theorem~\ref{th:oup-bpp}.
\end{proof}

\section{Randomized computations with oblivious Merlin--Arthur oracles}\label{sec:ma}

\begin{theorem}\label{th:oblivious-ma}
$\BPP^{\sOprMA}=\BPP^{\ONP}$ and $\BPP^{\prOMA}=\BPP^{\prONP}$. In particular, $\P^{\prOMA}\subseteq\BPP^{\prONP}$.
\end{theorem}
\begin{proof}
The containments ``$\supseteq$'' follow from $\ONP\subseteq\sOprMA$ and $\prONP\subseteq\prOMA$. Let $L\in\BPP^{\Pi}$ via a machine $M$, where $\Pi\in\sOprMA$ (respectively, $\Pi\in\prOMA$). By amplification, we may assume that $|G^\Pi_{M,L(x)}(x)|\ge\frac78\,2^{\ell(|x|)}$ for every $x$. Let $m(n)$ bound the lengths of the queries of $M$ on inputs of length $n$. Let $\Gamma$ and $p$ be given by Lemma~\ref{lem:sample}; in the strict case, $\Gamma=(K,\overline K)$. In both cases, if $x\in\Pi_\YES$, then $(x,r)\in\Gamma_\YES$ for every $r$, and if $x\in\Pi_\NO$, then $(x,r)\in\Gamma_\NO$ with probability at least $3/4$.

The new machine $M'$ uses a random string $(h,\beta)$, where $h$ is a random string of $M$ and the \emph{block} $\beta$ is a list of $k=k(n)$ strings $r_1,\ldots,r_k$ of length $p(m(n))$. It simulates $M$ with $h$ and answers each query $x$ of $M$ as follows: it asks the queries $(x,r_j)$ for $j=1,\ldots,k$, where $r_j$ is cut to the length $p(|x|)$, and it answers positively if and only if all these queries are answered positively. (A query that occurs several times is asked once; since $M$ does not repeat queries, neither does $M'$.) Call the block $\beta$ \emph{good} if, for every $x\in\Pi_\NO$ of length at most $m(n)$, some query $(x,r_j)$ belongs to $\Gamma_\NO$. For a fixed $x\in\Pi_\NO$, a random block fails this condition with probability at most $4^{-k}$. Choose $k=O(m(n))$ with $2^{m(n)+1}4^{-k}\le1/8$. Then, by the union bound, the block is good with probability at least $7/8$.

Suppose that $\beta$ is good, and let $O'$ be a language consistent with $\Gamma$. Let $O_\beta$ be the language that contains a string $x$ of length at most $m(n)$ if $(x,r_j)\in O'$ for all $j$, and that coincides with $\Pi_\YES$ at the other lengths. It is consistent with $\Pi$: if $x\in\Pi_\YES$, then $(x,r_j)\in\Gamma_\YES\subseteq O'$ for all $j$, and if $x\in\Pi_\NO$ has length at most $m(n)$, then some $(x,r_j)$ belongs to $\Gamma_\NO$ and not to $O'$. The queries of $M$ are answered according to $O_\beta$, so $M'^{O'}(x;h,\beta)=M^{O_\beta}(x;h)$, and this output is $L(x)$ if $h\in G^\Pi_{M,L(x)}(x)$. Therefore, the random string $(h,\beta)$ forces the output $L(x)$ in $M'$ whenever $h\in G^\Pi_{M,L(x)}(x)$ and $\beta$ is good, which happens with probability at least $1-\frac18-\frac18=\frac34$. Thus $L\in\BPP^{K}\subseteq\BPP^{\ONP}$ (respectively, $L\in\BPP^\Gamma\subseteq\BPP^{\prONP}$).
\end{proof}

For a promise problem $\Pi$, a language $L$ is in $\OtP^\Pi$ if there are a deterministic polynomial-time oracle machine $V$ and strings $y_n$ and $z_n$ of polynomial length such that, for every $x\in\bit^n$ and every language $O$ consistent with $\Pi$, if $x\in L$, then $V^O(x,y_n,z)=1$ for every $z$, and if $x\notin L$, then $V^O(x,y,z_n)=0$ for every $y$. Thus the irrefutable certificates work for all answers to the queries outside the promise set, as with the loose access of~\cite{HVW26}, where it is shown that $\prOtP$ is low for $\OtP$: $\OtP^{\prOtP}=\OtP$~\cite[Theorem~4.6]{HVW26}.

\begin{proposition}\label{prop:bpp-o2}
$\BPP^\Pi\subseteq\OtP^\Pi$ for every promise problem $\Pi$. Consequently, $\BPP^{\prOtP}=\ZPP^{\prOtP}=\OtP$, and $\BPP^{\prONP}\subseteq\BPP^{\prOMA}\subseteq\OtP$.
\end{proposition}
\begin{proof}
Let $L\in\BPP^\Pi$ via a machine $M$ that uses random strings of length $m$ on inputs of length $n$; by amplification, we may assume that $|G^\Pi_{M,L(x)}(x)|\ge\frac78\,2^m$ for every $x\in\bit^n$. By the Chernoff bound (see~\cite[Corollary~A.15]{AB09}), there is an odd integer $k=O(n+m)$ such that at most $k/2$ of $k$ independent events of probability at least $7/8$ each occur with probability less than $2^{-(n+m)}$. For a fixed $x\in\bit^n$, a fixed $s\in\bit^m$, and independent uniformly distributed $r_1,\ldots,r_k\in\bit^m$, the strings $r_i\oplus s$ are independent and uniformly distributed; hence at most $k/2$ of them belong to $G^\Pi_{M,L(x)}(x)$ with probability less than $2^{-(n+m)}$. By the union bound over $x$ and $s$, there is a list $R_n=(r_1,\ldots,r_k)$ such that, for every $x\in\bit^n$ and every $s\in\bit^m$, more than half of the strings $r_i\oplus s$ belong to $G^\Pi_{M,L(x)}(x)$.

The certificates of the $\OtP^\Pi$ verifier are lists of $k$ strings of length $m$. For $R=(r_1,\ldots,r_k)$ and $S=(s_1,\ldots,s_k)$, let
\[
 V^O(x,R,S)=\mathrm{Maj}\bigl\{M^O(x;r_i\oplus s_j):1\le i,j\le k\bigr\},
\]
and let $y_n=z_n=R_n$. If $R=R_n$, then for every $j$, more than half of the strings $r_i\oplus s_j$ belong to $G^\Pi_{M,L(x)}(x)$ and force the output $L(x)$; hence more than half of the $k^2$ values are equal to $L(x)$ for every language $O$ consistent with $\Pi$. If $S=R_n$, the same holds with the roles of $R$ and $S$ exchanged. Hence $L\in\OtP^\Pi$.

By~\cite[Theorem~4.6]{HVW26}, $\OtP^{\prOtP}=\OtP$; hence $\BPP^{\prOtP}\subseteq\OtP$. Also, $\OtP\subseteq\P^{\prOtP}\subseteq\ZPP^{\prOtP}\subseteq\BPP^{\prOtP}$; for the last containment, repeat a zero-error computation twice and output~$0$ if both runs output~$\dontknow$. Finally, $\prOMA\subseteq\prOtP$~\cite[Proposition~4.2]{HV26a}, so $\BPP^{\prONP}\subseteq\BPP^{\prOMA}\subseteq\OtP$.
\end{proof}

\begin{corollary}\label{cor:bppproma-o2}
$\BPP^{\prOMA}=\BPP^{\prONP}\subseteq\OtP$.
\end{corollary}

Proposition~\ref{prop:bpp-o2} extends the containment $\BPP\subseteq\OtP$ of~\cite{CR06}, and Corollary~\ref{cor:bppproma-o2} strengthens the containment $\P^{\prOMA}\subseteq\OtP$ of~\cite[Corollary~4.4]{HV26a}. In Appendix~\ref{sec:consistent}, we show that $\OtP$ also contains every language decided with bounded error with access to a problem in $\prOtP$ through a consistent language; the proof of Proposition~\ref{prop:bpp-o2} does not give this.

\section{From two-sided to zero error with a promise \texorpdfstring{$\ONP$}{ONP} oracle}\label{sec:zero}

\begin{theorem}\label{th:small-circuit}
For every language $A\in\Ppoly$ and every $L\in\BPP^A$, there is a promise problem $\Pi\in\prONP$ such that $L\in\ZPP^{A,\Pi}$. Thus $\BPP^A\subseteq\ZPP^{A,\prONP}$.
\end{theorem}
\begin{proof}
Let $M$ be a probabilistic oracle machine such that $M^A$ decides $L$ with error at most $1/12$. On inputs of length $n$, let $M$ use $R=R(n)\ge1$ random bits and stop in time $T=T(n)$ for every oracle; in particular, its queries have length at most $T$. All quantities below depend on $n$.

\emph{Candidates.} Let $s$ be a polynomial such that, for every $m$, the set $A\cap\bit^m$ is decided by a circuit of size at most $s(m)$. A \emph{candidate} is a tuple $c=(c_0,\ldots,c_T)$ of circuits, where $c_m$ has $m$ inputs and size at most $s(m)$. Candidates are encoded by strings of length exactly $K=K(n)$, polynomial in $n$, so that every string of this length encodes a candidate (an incorrect description encodes the constant~$0$ circuit). A candidate $c$ answers a query $q$ of length at most $T$ by $c(q)=c_{|q|}(q)$; thus $M^c(x;r)$ is computable in polynomial time from $x$, $r$ and $c$. Let $C_n$ be a candidate consisting of circuits that decide $A$; then $M^{C_n}(x;r)=M^A(x;r)$.

\emph{Parameters.} By the Chernoff bound (see~\cite[Corollary~A.15]{AB09}), there is a constant $\gamma>0$ such that, if each of $h$ independent runs of an algorithm outputs a value $v$ with probability at least $5/6$, then the majority of their outputs differs from $v$ with probability at most $2^{-\gamma h}$. Let $t=O(K)$ be such that $2^K(11/12)^t<1/4$. Let $D=hR$ and $k=K+D+2$, where $h=O(\log(K+R))$ is such that $\eps=2^{-\gamma h}$ satisfies $k\eps\le1/4$; such $h$ exists, since $k$ grows linearly in $h$, while $\eps$ decreases exponentially. In particular, $\eps\le1/2$.

\emph{Amplification and samples.} For a candidate $c$ and $z=(z_1,\ldots,z_h)\in(\bit^R)^h=\bit^D$, let $B^c(x;z)$ be the majority of $M^c(x;z_1),\ldots,M^c(x;z_h)$. A candidate $c$ is \emph{good for $x$} if $\Pr_z[B^c(x;z)\ne L(x)]\le\eps$. A \emph{sample} is a list $Q$ of at most $tT$ pairs $(q,\beta)$ with $|q|\le T$ and $\beta\in\bit$. It is \emph{correct} if $\beta=A(q)$ for each of its pairs. A candidate $c$ \emph{agrees} with $Q$ if $c(q)=\beta$ for each pair $(q,\beta)$ in $Q$. Note that $C_n$ agrees with every correct sample.

\begin{claim}\label{cl:learn}
Let $x\in\bit^n$. Then $C_n$ is good for $x$. Moreover, let $Q$ consist of the pairs $(q,A(q))$ for all queries $q$ made by $M^A(x;r^{(1)}),\ldots,M^A(x;r^{(t)})$ for independent uniformly distributed $r^{(1)},\ldots,r^{(t)}\in\bit^R$. Then $Q$ is a correct sample, and with probability at least $3/4$, every candidate that agrees with $Q$ is good for $x$.
\end{claim}
\begin{proof}
For a candidate $c$, let $E_c$ be the set of $r\in\bit^R$ such that $M^A(x;r)$ makes a query $q$ with $c(q)\ne A(q)$. If $r\notin E_c$, then $M^c(x;r)$ makes the same queries and receives the same answers as $M^A(x;r)$; hence $M^c(x;r)=M^A(x;r)$. Therefore, if $\Pr_r[r\in E_c]\le1/12$, then $\Pr_r[M^c(x;r)=L(x)]\ge5/6$, and by the choice of $\gamma$, the majority of $h$ independent runs differs from $L(x)$ with probability at most $\eps$. Thus $c$ is good for $x$. In particular, $C_n$ is good for $x$, because $E_{C_n}=\emptyset$.

Now let $c$ be a candidate that is not good for $x$. Then $\Pr_r[r\in E_c]>1/12$. If $r^{(j)}\in E_c$ for some $j$, then $Q$ contains a pair $(q,A(q))$ with $c(q)\ne A(q)$. Therefore, $c$ agrees with $Q$ with probability less than $(11/12)^t$. By the union bound over the $2^K$ candidates, some candidate that is not good for $x$ agrees with $Q$ with probability less than $2^K(11/12)^t<1/4$.
\end{proof}

\emph{The promise problem.} For $x\in\bit^n$, a sample $Q$, a list $S=(s_1,\ldots,s_k)\in(\bit^D)^k$, and a bit $b$, a pair $(c,\rho)\in\bit^K\times\bit^D$ \emph{refutes} $(x,Q,S,b)$ if $c$ agrees with $Q$ and $B^c(x;\rho\oplus s_i)\ne b$ for every $i=1,\ldots,k$. This relation is decidable in polynomial time. Encode the tuples $(x,Q,S,b)$ by strings $\langle x,Q,S,b\rangle$ of length $\lambda(n)$, where $\lambda$ is a strictly increasing polynomial, and let
\begin{align*}
 \Pi_\YES&=\{\langle x,Q,S,b\rangle:Q\text{ is correct and }b\ne L(x)\},\\
 \Pi_\NO&=\{\langle x,Q,S,b\rangle:\text{no pair }(c,\rho)\text{ refutes }(x,Q,S,b)\}.
\end{align*}

\begin{claim}\label{cl:yes}
If $\langle x,Q,S,b\rangle\in\Pi_\YES$, then $\Pr_\rho[(C_n,\rho)\text{ refutes }(x,Q,S,b)]\ge3/4$. In particular, $\Pi_\YES\cap\Pi_\NO=\emptyset$.
\end{claim}
\begin{proof}
The candidate $C_n$ agrees with the correct sample $Q$, and it is good for $x$ by Claim~\ref{cl:learn}. Since $b\ne L(x)$ and every string $\rho\oplus s_i$ is uniformly distributed, $\Pr_\rho[B^{C_n}(x;\rho\oplus s_i)=b]\le\eps$ for every $i$. By the union bound, $\Pr_\rho[\exists i\ B^{C_n}(x;\rho\oplus s_i)=b]\le k\eps\le1/4$.
\end{proof}

\begin{claim}\label{cl:pronp}
$\Pi\in\prONP$.
\end{claim}
\begin{proof}
For a query $y$ and a witness $(c,\rho_1,\ldots,\rho_{|y|+1})$, the verifier accepts if and only if $y=\langle x,Q,S,b\rangle$ for some $x,Q,S,b$, and some pair $(c,\rho_j)$ refutes $(x,Q,S,b)$. It rejects every query in $\Pi_\NO$ with every witness. For the length $\lambda=\lambda(n)$, the oblivious witness consists of $C_n$ and a list $\rho_1,\ldots,\rho_{\lambda+1}$ such that, for every $\langle x,Q,S,b\rangle\in\Pi_\YES\cap\bit^{\lambda}$, some pair $(C_n,\rho_j)$ refutes $(x,Q,S,b)$; at other lengths, $\Pi_\YES$ is empty. Such a list exists: by Claim~\ref{cl:yes}, for independent uniformly distributed $\rho_1,\ldots,\rho_{\lambda+1}\in\bit^D$, the list fails for a fixed query with probability at most $4^{-(\lambda+1)}$, and there are at most $2^\lambda$ queries of length $\lambda$.
\end{proof}

\begin{claim}\label{cl:shifts}
Let $x\in\bit^n$, and let $Q$ be a sample such that every candidate that agrees with $Q$ is good for $x$. Then, for independent uniformly distributed $s_1,\ldots,s_k\in\bit^D$, $\Pr_S[\langle x,Q,S,L(x)\rangle\in\Pi_\NO]\ge3/4$.
\end{claim}
\begin{proof}
Fix a candidate $c$ that agrees with $Q$ and a string $\rho\in\bit^D$. The strings $\rho\oplus s_1,\ldots,\rho\oplus s_k$ are independent and uniformly distributed, and $c$ is good for $x$. Therefore, $(c,\rho)$ refutes $(x,Q,S,L(x))$ with probability at most $\eps^k\le2^{-k}$. By the union bound over the $2^{K+D}$ pairs $(c,\rho)$, some pair refutes $(x,Q,S,L(x))$ with probability at most $2^{K+D-k}=1/4$.
\end{proof}

\emph{The algorithm.} On input $x\in\bit^n$, the machine
\begin{enumerate}
\item computes the sample $Q$ of Claim~\ref{cl:learn} by running $M^A(x;r^{(j)})$ for $t$ independent random strings $r^{(j)}$;
\item chooses independent random strings $s_1,\ldots,s_k\in\bit^D$ and lets $S=(s_1,\ldots,s_k)$;
\item queries $\Pi$ on $y_0=\langle x,Q,S,0\rangle$ and $y_1=\langle x,Q,S,1\rangle$;
\item outputs~$0$ if the answer on $y_0$ is negative, outputs~$1$ if the answer on $y_0$ is positive and the answer on $y_1$ is negative, and outputs~$\dontknow$ otherwise.
\end{enumerate}
It runs in polynomial time. Since the sample $Q$ is correct, $y_{1-L(x)}\in\Pi_\YES$. Therefore, the answer on $y_{1-L(x)}$ is positive, and the machine never outputs $1-L(x)$. By Claims~\ref{cl:learn} and~\ref{cl:shifts}, for at least a $\frac34\cdot\frac34=\frac9{16}$ fraction of the random strings $(r^{(1)},\ldots,r^{(t)},S)$, we have $y_{L(x)}\in\Pi_\NO$. For each of them, the answer on $y_{L(x)}$ is negative, and the machine outputs $L(x)$ for every language consistent with $\Pi$. Since $9/16>1/2$, $L\in\ZPP^{A,\Pi}$.
\end{proof}

\begin{corollary}\label{cor:zero}
$\BPP^{\ONP}\subseteq\ZPP^{\prONP}$.
\end{corollary}
\begin{proof}
Let $L\in\BPP^A$ for a language $A\in\ONP\subseteq\Ppoly$, and let $\Pi\in\prONP$ be given by Theorem~\ref{th:small-circuit}. The problem $(A,\overline A)\oplus\Pi$ is in $\prONP$: its verifier applies the verifier for $A$ or for $\Pi$, depending on the tag, and the pair of the oblivious witnesses for $A$ and for $\Pi$ for the corresponding lengths serves as its oblivious witness. Thus $L\in\ZPP^{(A,\overline A)\oplus\Pi}\subseteq\ZPP^{\prONP}$.
\end{proof}

Since every problem in $\prONP$ has a consistent language in $\NP$, $\ZPP^{\prONP}\subseteq\ZPP^{\NP}$; hence $\BPP^{\ONP}\subseteq\ZPP^{\NP}$.

By Theorem~\ref{th:oblivious-ma}, also $\BPP^{\sOprMA}\subseteq\ZPP^{\prONP}$.

For every language $A\in\Ppoly$, also $\BPP^A\subseteq\P^{A,\OMIN}$~\cite[Lemma~6.12 and Theorem~3.4]{HVW26}, by derandomization with a pseudorandom list computed with an oracle in $\OLtP=\OMIN$. In particular, $\BPP^{\ONP}\subseteq\P^{\ONP,\OMIN}\subseteq\SOUP^{\ONP}$~\cite[Corollary~6.13]{HVW26}, and $\P^{\ONP,\OMIN}\subseteq\P^{\OMIN,\prONP}\subseteq\OtP$~\cite[Corollary~5.6]{HV26a}. We do not know whether either of the classes $\ZPP^{\prONP}$ and $\P^{\ONP,\OMIN}$ contains the other.

The proof of Theorem~\ref{th:small-circuit} uses that the oracle is a language with polynomial-size circuits: the sample is labeled with its answers, and $C_n$ agrees with every correct sample. The answers of a promise oracle outside its promise set do not have this property, and we do not know whether $\BPP^{\prONP}\subseteq\ZPP^{\prONP}$.

With a language oracle, the class $\ZPP^{\prONP}$ is closed under bounded-error computations.

\begin{theorem}\label{th:closure}
Let $\mathcal C=\ZPP^{\prONP}$. Then $\mathcal C\subseteq\Ppoly$, and $\ZPP^{A,\prONP}\subseteq\mathcal C$ for every language $A\in\mathcal C$. Consequently, $\P^{\mathcal C}=\ZPP^{\mathcal C}=\BPP^{\mathcal C}=\mathcal C$, where the oracles are languages in $\mathcal C$.
\end{theorem}
\begin{proof}
Let $L\in\ZPP^\Pi$ via a machine $M$, where $\Pi\in\prONP$ has a verifier $V$ and oblivious witnesses $w_m$. The language $O=\{q:V(q,w_{|q|})=1\}$ is consistent with $\Pi$, and it is in $\Ppoly$. Run $M$ with the oracle $O$ independently $n+1$ times and output the first answer different from~$\dontknow$. For a fixed input of length $n$, all runs output~$\dontknow$ with probability at most $2^{-(n+1)}$; hence some choice of the random strings gives the correct answer on all inputs of length $n$. Fixing it and replacing the oracle by circuits for $O$ at all lengths of the queries gives circuits of polynomial size for $L$. Thus $\mathcal C\subseteq\Ppoly$.

Now let $L\in\ZPP^{A,\Pi}$ via a machine $M$, where $\Pi\in\prONP$, and let $A\in\ZPP^\Gamma$ via a machine $N$, where $\Gamma\in\prONP$. By amplification, we may assume that the set $G(x)=G^{(A,\overline A)\oplus\Pi}_{M,L(x)}(x)$ satisfies $|G(x)|\ge\frac34\,2^{\ell(|x|)}$. Let $T=T(n)$ bound the running time of $M$. The new machine uses a random string $(h,P)$, where $h$ is a random string of $M$ and $P$ consists of a \emph{pool} of $T+4$ random strings of $N$ for every length $m\le T$. It simulates $M$ with $h$ and answers each query $q$ to $A$ by running $N$ on $q$ with the strings of the pool for $|q|$ and taking the first answer different from~$\dontknow$; if all these answers are~$\dontknow$, it outputs~$\dontknow$. For a fixed $q$, no string of the pool for $|q|$ belongs to $G^\Gamma_{N,A(q)}(q)$ with probability at most $2^{-(T+4)}$. By the union bound over the at most $2^{T+1}$ strings $q$ of length at most $T$, with probability at least $7/8$, every pool contains, for every string $q$ of its length, a random string that forces the output $A(q)$ of $N$ on $q$. Since $N$ never outputs a wrong answer, every answer to a query to $A$ is correct, and the new machine never outputs a wrong answer. If every pool has the above property and $h\in G(x)$, then the output is $L(x)$ for every language consistent with $\Gamma\oplus\Pi$. This happens with probability at least $\frac78\cdot\frac34>\frac12$. Thus $L\in\ZPP^{\Gamma\oplus\Pi}\subseteq\mathcal C$.

Finally, for a language $A\in\mathcal C$, we have $A\in\Ppoly$, and Theorem~\ref{th:small-circuit} gives $\BPP^A\subseteq\ZPP^{A,\prONP}\subseteq\mathcal C$. The other containments are immediate.
\end{proof}

Theorem~\ref{th:closure} does not give $\BPP^{\prONP}\subseteq\ZPP^{\prONP}$, since its oracles are languages. It would give this containment if every problem $\Pi\in\prONP$ were consistent with a language $A\in\ZPP^{\prONP}$: a machine that witnesses $L\in\BPP^\Pi$ also decides $L$ with bounded error with the oracle $A$, and $\BPP^A\subseteq\ZPP^{\prONP}$.

For a language $A$, we have $\BPP^{\ZPP^A}=\BPP^A$, since $A\in\ZPP^A$ and $\BPP^{\BPP^A}=\BPP^A$. By analogy, one might expect $\BPP^{\ZPP^{\prONP}}=\BPP^{\prONP}$, where the oracles of the left-hand side are languages in $\ZPP^{\prONP}$. Theorem~\ref{th:closure} shows instead that $\BPP^{\ZPP^{\prONP}}=\ZPP^{\prONP}\subseteq\BPP^{\prONP}$, and the converse containment is the question of whether $\BPP^{\prONP}\subseteq\ZPP^{\prONP}$: a problem in $\prONP$ is not a language, and we do not know whether it is consistent with a language in $\ZPP^{\prONP}$.

The class $\ZPP^{\prONP}$ also contains the languages that are in $\OMA$ together with their complements.

\begin{proposition}\label{prop:oma-coma}
$\OMA\cap\co\OMA\subseteq\ZPP^{\prONP}$.
\end{proposition}
\begin{proof}
Let $L\in\OMA\cap\co\OMA$. By Lemma~\ref{lem:sample}(\ref{sample:promise}) applied to $(L,\overline L)$ and to $(\overline L,L)$, there are $\Gamma^1,\Gamma^0\in\prONP$ and a polynomial $p$ such that, for every $x$, every $r\in\bit^{p(|x|)}$, and every $b\in\bit$: if $L(x)=b$, then $(x,r)\in\Gamma^b_\YES$, and if $L(x)\ne b$, then $(x,r)\in\Gamma^b_\NO$ with probability at least $15/16$ over $r$. On input $x$, choose $r$ and ask $(x,r)$ to both $\Gamma^1$ and $\Gamma^0$. Output $1-b$ if the answer of $\Gamma^b$ is negative for some $b$, and~$\dontknow$ otherwise. The problem $\Gamma^{L(x)}$ always answers positively, so the output is never wrong, and the two answers cannot both be negative. With probability at least $15/16$, the query to $\Gamma^{1-L(x)}$ is in $\Gamma^{1-L(x)}_\NO$, and the output is $L(x)$. Thus $L\in\ZPP^{\Gamma^0\oplus\Gamma^1}\subseteq\ZPP^{\prONP}$.
\end{proof}

\section{Simulation by a promise Merlin--Arthur oracle}\label{sec:prma}

\begin{lemma}\label{lem:optimization}
There is a promise problem $\Gamma_{\mathrm{opt}}\in\prMA$ with the following property. Given a circuit $F(r,w)$ with $r\in\bit^a$ and $w\in\bit^b$, and a positive integer $g$ in unary, an $\FP^{\Gamma_{\mathrm{opt}}}$ procedure outputs a string $w'$ and a number $v'$ such that $\Pr_r[F(r,w')=1]\ge v-1/g$ and $|v'-v|\le1/g$, where $v=\max_w\Pr_r[F(r,w)=1]$.
\end{lemma}
\begin{proof}
For a prefix $u$ of a string of length $b$, let $v_u$ be the maximum of $\Pr_r[F(r,w)=1]$ over all $w$ that extend $u$. The instances of $\Gamma_{\mathrm{opt}}$ are tuples $(F,u,\tau,1^d)$, where $\tau\in[0,1]$ is rational; such an instance is positive if $v_u\ge\tau$ and negative if $v_u\le\tau-1/d$. Merlin sends an extension $w$ of $u$, and Arthur estimates $\Pr_r[F(r,w)=1]$ by the fraction of accepting samples among $4d^2$ independent random strings and accepts if the estimate is at least $\tau-1/(2d)$. By Chebyshev's inequality (see~\cite[Lemma~A.12]{AB09}), the estimate has error less than $1/(2d)$ with probability at least $3/4$; hence this is a $\prMA$ protocol.

Let $\eta=1/(g(b+2))$ and $d=1/\eta$. First, ask the queries $(F,\varepsilon,j\eta,1^d)$ for $j=0,1,\ldots,d$, and let $\tau_*$ be the largest threshold $j\eta$ answered positively (the threshold $0$ is always answered positively). The threshold $\tau_*$ is not a promised negative instance, so $v>\tau_*-\eta$, and the largest grid point at most $v$ is a promised positive instance, so $\tau_*\ge v-\eta$. Let $v'=\tau_*$ and $\tau=\max\{0,\tau_*-\eta\}$; then $v\ge\tau\ge v-2\eta$.

Next, maintain a prefix $u$ with $v_u\ge\tau$, starting with the empty prefix. Ask the query $(F,u0,\tau,1^d)$. If the answer is positive, then $v_{u0}>\tau-\eta$; replace $u$ by $u0$ and $\tau$ by $\max\{0,\tau-\eta\}$. If the answer is negative, then $v_{u0}<\tau$, hence $v_{u1}=v_u\ge\tau$; replace $u$ by $u1$. After $b$ steps, $u=w'$ is a string with $\Pr_r[F(r,w')=1]=v_u\ge v-2\eta-b\eta\ge v-1/g$. The inequalities used here hold for all possible answers of the oracle.
\end{proof}

For a language $A\in\ONP$ with a verifier $V$ and a polynomial bound $T$ on the lengths of the queries considered, a \emph{bundle} $w$ consists of one string $w_m$ for every length $m\le T$, and $A_w=\{q:V(q,w_{|q|})=1\}$. Every predicate $A_w$ is \emph{sound}: $A_w\subseteq A$. The bundle $w^*$ of the oblivious witnesses gives $A_{w^*}=A\cap\bit^{\le T}$.

\begin{lemma}\label{lem:repair}
Let $A\in\ONP$, and let $M$ be a probabilistic oracle transducer that makes at most $T=T(n)\ge1$ queries, each of length at most $T$, on inputs of length $n$. There are a promise problem $\Gamma\in\prMA$ and an $\FP^\Gamma$ procedure that, given $x$ and $1^d$, outputs a bundle $w$ such that the computations of $M^{A_w}(x;r)$ and $M^A(x;r)$ coincide for at least a $1-1/d$ fraction of the random strings $r$.
\end{lemma}
\begin{proof}
Let $J$ be the power of two with $T\le J<2T$, and let $\delta=1/d$. The procedure computes bundles $w^{(1)},\ldots,w^{(T)}$ and outputs $w^{(T)}$. Let $P_0=\emptyset$ and $P_i=A_{w^{(i)}}$ for $i\ge1$.

At stage $i\ge1$, let $\mathrm{Q}_i(r,j)$ be the $j$th query of $M^{P_{i-1}}(x;r)$ for $r$ a random string of $M$ and $j\in\{1,\ldots,J\}$, and let $F_i(r,j,w)=1$ if this query exists and belongs to $A_w$, and $F_i(r,j,w)=0$ otherwise. The procedure applies Lemma~\ref{lem:optimization} to $F_i$ with $g=\lceil2T^2/\delta\rceil$ and lets $w^{(i)}$ be the resulting bundle. Since $A_w\subseteq A$ for every $w$ and $F_i(r,j,w^*)=1$ for every existing query in $A$,
\[
 \Pr_{r,j}[\mathrm{Q}_i(r,j)\text{ exists},\ \mathrm{Q}_i(r,j)\in A\setminus P_i]
 =\Pr_{r,j}[F_i(r,j,w^*)=1]-\Pr_{r,j}[F_i(r,j,w^{(i)})=1]\le\frac1g\le\frac\delta{2T^2}.
\]
Let $B_i$ be the set of random strings $r$ such that the computation of $M^{P_{i-1}}(x;r)$ makes a query in $A\setminus P_i$. Every such $r$ contributes at least $1/J$ to the probability above for its uniformly distributed $j$, so $\Pr_r[B_i]\le J\delta/(2T^2)\le\delta/T$.

Fix $r\notin B_1\cup\dots\cup B_T$. Since all predicates $P_i$ are sound, a wrong answer in a computation $M^{P_i}(x;r)$ is a negative answer to a query in $A$. Consider the first wrong answer in $M^{P_{i-1}}(x;r)$, if any. Up to this query, the queries in $A$ are answered positively by $P_{i-1}$ and, since $r\notin B_i$, by $P_i$; the other queries are answered negatively by both predicates. Hence $M^{P_i}(x;r)$ follows $M^{P_{i-1}}(x;r)$ up to this query and answers it correctly. Therefore, the number of correct answers before the first wrong answer increases at every stage, unless there are no wrong answers. Since there are at most $T$ queries, the computation $M^{P_T}(x;r)$ has no wrong answers and coincides with $M^A(x;r)$. Finally, $\Pr_r[B_1\cup\dots\cup B_T]\le\delta$. All guarantees of Lemma~\ref{lem:optimization} hold for all possible answers of the oracle, and all circuits involved have polynomial size, since each $P_i$ is given by one bundle.
\end{proof}

\begin{theorem}\label{th:ma}
$\BPP^{\ONP}\subseteq\P^{\prMA}$.
\end{theorem}
\begin{proof}
Let $L\in\BPP^A$ for $A\in\ONP$ via a machine $M$ with error at most $1/16$. On input $x$, compute a bundle $w$ by Lemma~\ref{lem:repair} with $d=16$. Then $\Pr_r[M^{A_w}(x;r)=L(x)]\ge7/8$. Ask the query $(x,w)$ to the problem in $\pr\BPP$ that is positive if $\Pr_r[M^{A_w}(x;r)=1]\ge3/4$ and negative if $\Pr_r[M^{A_w}(x;r)=1]\le1/4$. Since $\pr\BPP\subseteq\prMA$, the oracles combine into one problem in $\prMA$.
\end{proof}

\begin{corollary}\label{cor:functional}
Every zero-error transducer with an oracle in $\ONP$ has a refinement in $\FP^{\prMA}$. In particular, $\FZPP^{\ONP}\subseteq\FP^{\prMA}$.
\end{corollary}
\begin{proof}
Let $M$ be a zero-error transducer with an oracle $A\in\ONP$ and a verifier $V$ for $A$, and let $x\in\bit^n$. Compute a bundle $w$ by Lemma~\ref{lem:repair} with $d=8$. Call a random string $r$ \emph{successful} if the computation of $M^{A_w}(x;r)$ coincides with $M^A(x;r)$ and outputs a value different from~$\dontknow$. The fraction of successful random strings is at least $1/2-1/8=3/8$. Let
\[
 B(r,y)=\bigl[M^{A_w}(x;r)=\dontknow\bigr]\lor\bigvee_qV(q,y_{|q|}),
\]
where $y$ is a bundle and $q$ ranges over the queries of $M^{A_w}(x;r)$ answered negatively. Since $A_w$ is sound, $r$ is successful if and only if $B(r,w^*)=0$. Moreover, $B(r,y)\le B(r,w^*)$ for every bundle $y$, since $A_y\subseteq A$. Hence, for every prefix $u$ of a random string, the fraction of successful random strings extending $u$ equals $1-\max_y\Pr_{r\supseteq u}[B(r,y)=1]$, which Lemma~\ref{lem:optimization} estimates. Let $m$ be the length of the random strings. Extend $u$ bit by bit, estimating both fractions for $u0$ and $u1$ with error at most $1/(16(m+1))$ and choosing the larger estimate. The fraction decreases by at most $1/(8(m+1))$ at each step, so it remains larger than $3/8-1/8>0$ after $m$ steps. Therefore, the resulting random string $r$ is successful, and the procedure outputs $M^{A_w}(x;r)=M^A(x;r)\ne\dontknow$. The guarantees hold for all possible answers, and the oracles combine into one problem in $\prMA$.
\end{proof}

For a promise oracle, we answer every query by the disjunction of the predicates given by a list of candidate witnesses, and we need the common set of forcing random strings required by Definition~\ref{def:rand}. We find the list by one application of Lemma~\ref{lem:optimization} to lists of candidates.

\begin{lemma}\label{lem:cover}
Let $\Gamma_{\mathrm{opt}}$ be as in Lemma~\ref{lem:optimization}. Given a circuit $F(r,w)$ with $r\in\bit^a$ and $w\in\bit^b$, and a positive integer $h$ in unary, an $\FP^{\Gamma_{\mathrm{opt}}}$ procedure outputs a list $C$ of $2h$ strings in $\bit^b$ such that, for every $w\in\bit^b$,
\[
 \Pr_r\bigl[F(r,w)=1\text{ and }F(r,u)=0\text{ for all }u\in C\bigr]\le\frac1h.
\]
\end{lemma}
\begin{proof}
Apply Lemma~\ref{lem:optimization} with $g=2h$ to the circuit $F'(r,(u_1,\ldots,u_{2h}))=\bigvee_{i=1}^{2h}F(r,u_i)$, and let $C=(u_1,\ldots,u_{2h})$ be the resulting list. Let $v$ be the maximum of $\Pr_r[F'(r,C')=1]$ over all lists $C'$ of $2h$ strings in $\bit^b$; thus $\Pr_r[F'(r,C)=1]\ge v-1/(2h)$. For $i\le2h$, let $E_i$ be the event that $F(r,u_i)=1$ and $F(r,u_k)=0$ for all $k\ne i$. These events are disjoint, so $\Pr_r[E_i]\le1/(2h)$ for some $i$. Fix $w$, let $D$ be the event in the statement, and let $C'$ be the list $C$ with $u_i$ replaced by $w$. The circuit $F'$ accepts $(r,C')$ if it accepts $(r,C)$ and $E_i$ does not occur, and also if $D$ occurs. These two events are disjoint, so
\[
 v\ge\Pr_r[F'(r,C')=1]\ge\Pr_r[F'(r,C)=1]-\Pr_r[E_i]+\Pr_r[D].
\]
Hence $\Pr_r[D]\le v-\Pr_r[F'(r,C)=1]+\Pr_r[E_i]\le1/(2h)+1/(2h)=1/h$. The guarantee of Lemma~\ref{lem:optimization} holds for all possible answers of the oracle, and so does this bound.
\end{proof}

\begin{theorem}\label{th:adaptive-prma}
$\BPP^{\prONP}\subseteq\P^{\prMA}$. Consequently, $\BPP^{\prOMA}=\BPP^{\prONP}\subseteq\P^{\prMA}\cap\OtP$.
\end{theorem}
\begin{proof}
Let $L\in\BPP^\Pi$ via a machine $M$, where $\Pi\in\prONP$ has a verifier $V$. By amplification, we may assume that $|G^\Pi_{M,L(x)}(x)|\ge\frac78\,2^{\ell(|x|)}$ for every $x$. Let $x$ be an input, and let $t\ge1$ bound both the number and the lengths of the queries of $M$ on $x$. For a bundle $w$ of candidate witnesses for the lengths up to $t$, let $V_w(q)=V(q,w_{|q|})$. For the bundle $w^*$ of the oblivious witnesses, $V_{w^*}$ accepts every query in $\Pi_\YES$, and every $V_w$ rejects every query in $\Pi_\NO$.

We construct, with a $\prMA$ oracle, predicates $U_1,\ldots,U_t$, each given by a list of bundles and defined as the disjunction of the corresponding predicates $V_w$; the $j$th query of $M$ will be answered by $U_j$. Suppose that $U_1,\ldots,U_{j-1}$ have been constructed, and let $\mathrm{Q}_j(r)$ be the $j$th query of $M(x;r)$ when the earlier queries are answered by $U_1,\ldots,U_{j-1}$, respectively, if there is such a query. Apply Lemma~\ref{lem:cover} with $h=16t$ to the circuit $F(r,w)$ that accepts if $\mathrm{Q}_j(r)$ exists and $V_w(\mathrm{Q}_j(r))=1$, and let $U_j$ be given by the resulting list of bundles. For $w=w^*$, the lemma gives
\[
 \Pr_r\bigl[\mathrm{Q}_j(r)\text{ exists},\ \mathrm{Q}_j(r)\in\Pi_\YES,\text{ and }U_j(\mathrm{Q}_j(r))=0\bigr]\le\frac1{16t}.
\]
Moreover, $U_j$ rejects every query in $\Pi_\NO$.

Answering the $j$th query by $U_j$ gives a deterministic computation for every random string $r$. Its answers to the queries in $\Pi_\YES\cup\Pi_\NO$ are correct, except for a set of random strings of probability at most $t\cdot\frac1{16t}=\frac1{16}$. If all these answers are correct, then, since $M$ does not repeat queries, they are given by a language consistent with $\Pi$, and the output is $L(x)$ for every random string in $G^\Pi_{M,L(x)}(x)$. Hence the simulation outputs $L(x)$ with probability at least $7/8-1/16=13/16$. A final query to a problem in $\pr\BPP\subseteq\prMA$ distinguishes the probabilities at least $3/4$ and at most $1/4$ of output~$1$. All guarantees hold for all possible answers, and the oracles combine into one problem in $\prMA$. The rest follows from Theorem~\ref{th:oblivious-ma} and Proposition~\ref{prop:bpp-o2}.
\end{proof}

The predicates $U_j$ for different $j$ may answer the same query differently, and the language consistent with $\Pi$ that gives the answers on a random string $r$ may depend on $r$. This is why the proof needs a set of random strings that force the correct output for all languages consistent with $\Pi$. For access through a consistent language, see Appendix~\ref{sec:consistent}.

\section{Oracles in the loose oblivious unambiguous hierarchy}\label{sec:prouh}

Hirsch and Sokolov~\cite{HS15} introduced the loose unambiguous hierarchy $\pr\PUH$, built from promise problems in $\pr\UP$ with loose access, and showed that its closure under the operator $\BP$ is the polynomial hierarchy~\cite[Corollary~1]{HS15}. As in Toda's theorem, their proof uses the Valiant--Vazirani theorem (see~\cite[Theorem~17.18]{AB09}), which gives $\NP\subseteq\RP^{\pr\UP}$ with loose access. The input-oblivious version $\pr\POUH$ of this hierarchy~\cite{Hir26} behaves differently: bounded-error computations with oracles in it are in $\P^{\prMA}\cap\OMIN$.

For a promise problem $\Gamma$, a promise problem $\Pi$ is in $\pr\OUP^\Gamma$ if there are a deterministic polynomial-time oracle machine $V$, the \emph{verifier}, and strings $w^*_m$ of polynomial length, the \emph{oblivious unambiguous witnesses}, such that for every language $O$ consistent with $\Gamma$ and every $q\in\bit^m$: if $q\in\Pi_\YES$, then $V^O(q,w)=1$ if and only if $w=w^*_m$, and if $q\in\Pi_\NO$, then $V^O(q,w)=0$ for every $w$~\cite[Definition~2.1]{Hir26}. Let $\pr\POUHK_0=\pr\P$, $\pr\POUHK_{k+1}=\pr\OUP^{\pr\POUHK_k}$, and $\pr\POUH=\bigcup_k\pr\POUHK_k$; the class $\POUH$ consists of the languages in $\pr\POUH$~\cite[Definition~2.2]{Hir26}. Then $\P^{\pr\POUH}=\POUH$~\cite[Section~2.3]{Hir26}. Also, $\pr\POUHK_k\subseteq\pr\POUHK_{k+1}$: a problem $\Pi$ is in $\pr\OUP^\Pi$ via the verifier that asks its input to the oracle and accepts the empty witness if the answer is positive.

\begin{theorem}\label{th:prouh}
$\BPP^{\pr\POUH}\subseteq\P^{\prMA}\cap\OMIN$.
\end{theorem}

The first level is $\pr\POUHK_1=\pr\OUP$: a verifier can answer its queries to a problem in $\pr\P$ by a polynomial-time language consistent with this problem. Hence Theorem~\ref{th:prouh} gives $\BPP^{\pr\OUP}\subseteq\OMIN$, which strengthens $\BPP^{\pr\OUP}\subseteq\BPP^{\prONP}\subseteq\OtP$ (Corollary~\ref{cor:bppproma-o2}), since $\OMIN\subseteq\OtP$. It also gives another proof of $\OUP^{\BPP}\subseteq\OMIN$ (Corollary~\ref{cor:oup-bpp-omin}), since $\OUP^{\BPP}=\BP\pr\OUP\subseteq\BPP^{\pr\OUP}$ (Theorem~\ref{th:oup-bpp}). For the first level, the containment in $\P^{\prMA}$ follows also from Theorem~\ref{th:adaptive-prma}, since $\pr\OUP\subseteq\prONP$.

For language oracles, Theorem~\ref{th:prouh} follows from Theorem~\ref{th:ma} and known results. Indeed, $\POUH=\P^{\pr\POUH}$ is contained in $\OUM$ and in $\P^{\ONP}$~\cite[Corollary~5.3]{Hir26}, and $\OUM\subseteq\OMIN$~\cite[Theorem~4.5]{HV26b}. Hence $\BPP^{\POUH}\subseteq\BPP^{\ONP}\subseteq\P^{\prMA}$ by Theorem~\ref{th:ma}, and $\BPP^{\POUH}\subseteq\BPP^{\OMIN}=\OMIN$~\cite[Theorem~3.4 and Corollary~6.13]{HVW26}. Theorem~\ref{th:prouh} is new for loose access to promise problems in $\pr\POUH$.

For the containment in $\OMIN$, we replace the $\prMA$ oracle by a language in $\LtP$. The following lemma is implicit in the proofs of~\cite[Theorem~5.4]{HV26a} and~\cite[Theorem~3.5]{HV26b}. The size of a circuit is the number of its gates; fixing some inputs to constants and adding inputs that are not used do not increase it.

\begin{lemma}\label{lem:prma-l2p}
Every promise problem in $\prMA$ is consistent with a language in $\LtP$.
\end{lemma}
\begin{proof}
Let $\Gamma\in\prMA$ via a polynomial $s$ and a predicate $V$ as in Definition~\ref{def:oma}. Let $N(\ell)\ge8$ be a polynomial that bounds $s(\ell)$ and the sizes of the circuits $r\mapsto V(q,y,r)$ for $|q|=\ell$ and $y\in\bit^{s(\ell)}$. By~\cite[Lemma~3.4]{HV26b} (fact (F3) there), there are a language $B\in\OLtP$ and a deterministic polynomial-time oracle algorithm that computes from $1^N$ with the oracle $B$ strings $g_1,\ldots,g_K\in\bit^N$ such that, for every $N$-input circuit $C$ of size at most $N$, the fraction of indices $j$ with $C(g_j)=1$ differs from $\Pr_{z\in\bit^N}[C(z)=1]$ by at most $1/N$. On a query $q$ of length $\ell$, compute these strings for $N=N(\ell)$, let $g'_j$ be the prefix of length $s(\ell)$ of $g_j$, and accept if and only if, for some $y\in\bit^{s(\ell)}$, the fraction of indices $j$ with $V(q,y,g'_j)=1$ is at least $1/2$; this is one query to $\SAT$. For every $y$, fixing $q$ and $y$ and adding $N-s(\ell)$ unused inputs gives an $N$-input circuit of size at most $N$; hence this fraction differs from $\Pr_r[V(q,y,r)=1]$ by at most $1/N\le1/8$. Therefore, the algorithm accepts every $q\in\Gamma_\YES$ and rejects every $q\in\Gamma_\NO$, and the language $H$ that it decides is consistent with $\Gamma$. Finally, $H\in\P^{B,\SAT}$, where $B\in\OLtP\subseteq\LtP$ and $\SAT\in\LtP$~\cite[Theorem~7]{KP24}; hence $H\in\LtP$, since $\LtP$ is closed under polynomial-time Turing reductions~\cite[Lemma~3.1]{HV26b}.
\end{proof}

\begin{proof}[Proof of Theorem~\ref{th:prouh}]
\emph{Setting.} Let $L\in\BPP^\Pi$ via a machine $M$, where $\Pi\in\pr\POUHK_d$ for a constant $d\ge1$. Thus there are promise problems $\Pi_0\in\pr\P$ and $\Pi_i\in\pr\OUP^{\Pi_{i-1}}$ for $1\le i\le d$ with $\Pi_d=\Pi$. Let $V_i$ be a verifier for $\Pi_i$ with witnesses of length $p_i(m)$ for queries of length $m$, and let $A_0\in\P$ be a language consistent with $\Pi_0$. For every length $m$ such that $(\Pi_i)_\YES$ contains strings of length $m$, let $w^*_{i,m}$ be the oblivious unambiguous witness of $V_i$ for this length. By amplification, we may assume that $|G^\Pi_{M,L(x)}(x)|\ge\frac{31}{32}\,2^{\ell(|x|)}$ for every $x$; in particular, for every $x$ and every language $O$ consistent with $\Pi$,
\begin{equation}\label{eq:prouh-error}
 \Pr_r[M^O(x;r)\ne L(x)]\le1/32.
\end{equation}
Besides the running time of $M$, this inequality is the only property of $M$ that we use.

Fix the input length $n$. Since $d$ is constant, there are polynomials $t_d\le t_{d-1}\le\dots\le t_0=t$ in $n$ with the following properties for all oracle answers: on inputs of length $n$, the queries of $M$ have length at most $t_d$; on queries of length at most $t_i$, with witnesses of length $p_i(m)\le t$ for queries of length $m$, the queries of $V_i$ have length at most $t_{i-1}$; and all these runs make at most $t$ queries.

\emph{Simulated oracles.} A \emph{family} $S$ consists of finite sets $S_{i,m}\subseteq\bit^{p_i(m)}$ for $1\le i\le d$ and $m\le t_i$. Families are compared and united componentwise, and the size of $S$ is $\sum_{i,m}|S_{i,m}|$. A \emph{bundle} for the level $i$ is a family with exactly one string in $S_{i,m}$ for every $m\le t_i$ and empty sets at the other levels; we write $w_m$ for the string of a bundle $w$ for the length $m$. For a family $S$, let $B^S_0=A_0$ and, for $1\le i\le d$,
\[
 B^S_i=\bigl\{q\in\bit^{\le t_i}:V_i^{B^S_{i-1}}(q,s)=1\text{ for some }s\in S_{i,|q|}\bigr\}.
\]
Given $S$, these languages are decidable in time polynomial in $n$ and in the size of $S$, since $d$ is constant. Let $S^*$ be the family with $S^*_{i,m}=\{w^*_{i,m}\}$ if $w^*_{i,m}$ is defined and $S^*_{i,m}=\emptyset$ otherwise; its size is at most $d(t+1)$. For $x\in\bit^n$, let $P_S(x)=\Pr_r[M^{B^S_d}(x;r)=1]$.

For $i\ge1$, an answer of $B^T_i$ to a query $q$ is \emph{wrong} if $q\in(\Pi_i)_\YES\setminus B^T_i$ or $q\in(\Pi_i)_\NO\cap B^T_i$. The answers of $B^T_0=A_0$ are never wrong.

\begin{claim}\label{cl:prouh-basic}
Let $T$ be a family.
\begin{enumerate}
\item\label{basic:v} Let $1\le i\le d$, let $q$ be a query of length at most $t_i$, and let $s\in\bit^{p_i(|q|)}$. If the run of $V_i$ on $(q,s)$ with the oracle $B^T_{i-1}$ contains no wrong answer, then it rejects if $q\in(\Pi_i)_\NO$, and, if $q\in(\Pi_i)_\YES$, it accepts if and only if $s=w^*_{i,|q|}$.
\item\label{basic:good} If $T_{i',m}\supseteq S^*_{i',m}$ for all $i'\le i$ and all $m$, then no answer of $B^T_i$ to a query of length at most $t_i$ is wrong.
\item\label{basic:m} For every $x\in\bit^n$, the probability over $r$ that the run of $M$ on $(x;r)$ with the oracle $B^T_d$ contains no wrong answer and outputs $1-L(x)$ is at most $1/32$.
\end{enumerate}
Consequently, if $T\supseteq S^*$, then $|P_T(x)-L(x)|\le1/32$ for every $x\in\bit^n$. Also, for all families $T$ and $T'$ and every $x\in\bit^n$, we have $|P_T(x)-P_{T'}(x)|\le\delta+1/16$, where $\delta$ is the probability over $r$ that one of the runs of $M$ on $(x;r)$ with the oracles $B^T_d$ and $B^{T'}_d$ contains a wrong answer.
\end{claim}
\begin{proof}
For a language $B$ and $i\le d$, the language $\langle B\rangle_i=\bigl((B\cap\bit^{\le t_i})\setminus(\Pi_i)_\NO\bigr)\cup(\Pi_i)_\YES$ is consistent with $\Pi_i$. On every query of length at most $t_i$ on which the answer of $B$ is not wrong, it gives the same answer as $B$. Hence a run with the oracle $B^T_{i}$ that contains no wrong answer is the run with the oracle $\langle B^T_{i}\rangle_{i}$. This gives~(\ref{basic:v}), by the definition of oblivious unambiguous witnesses, and~(\ref{basic:m}), by~\eqref{eq:prouh-error} for the language $\langle B^T_d\rangle_d$. We prove~(\ref{basic:good}) by induction on $i$; the case $i=0$ is clear. For $i\ge1$, the queries of $V_i$ on queries of length at most $t_i$ have length at most $t_{i-1}$, so the answers of $B^T_{i-1}$ to them are not wrong by the induction hypothesis. By~(\ref{basic:v}), $V_i^{B^T_{i-1}}(q,w^*_{i,|q|})=1$ for every $q\in(\Pi_i)_\YES$ of length at most $t_i$, and $w^*_{i,|q|}\in T_{i,|q|}$; hence $q\in B^T_i$. Also, $V_i^{B^T_{i-1}}(q,s)=0$ for every $q\in(\Pi_i)_\NO$ of length at most $t_i$ and every $s$; hence $q\notin B^T_i$.

If $T\supseteq S^*$, the runs of $M$ with the oracle $B^T_d$ contain no wrong answers by~(\ref{basic:good}), and the first consequence follows from~(\ref{basic:m}). For the second one, the two runs on $r$ both output $L(x)$, unless one of them contains a wrong answer, or one of them contains no wrong answer and outputs $1-L(x)$. By~(\ref{basic:m}), the latter happens with probability at most $1/16$.
\end{proof}

\emph{The procedure.} Given $1^n$, the procedure computes a family $S$ with the oracle $\Gamma_{\mathrm{opt}}$ of Lemma~\ref{lem:optimization}. Let $J$ be the power of two with $t\le J<2t$, and let $h=32(2J)^d$. Start with the empty family $S$, and repeat the following \emph{round}.
\begin{enumerate}
\item \emph{Test.} Let $\Delta=\max_{x,W}|P_S(x)-P_{S\cup W}(x)|$, where $x$ ranges over $\bit^n$ and $W$ over the families with exactly one string in $W_{i,m}$ for all $i$ and $m$. Apply Lemma~\ref{lem:optimization} with $g=64$ to the circuit $F_0((c,r),(x,W,\sigma))$ that outputs $[M^{B^S_d}(x;r)=\sigma]$ if $c=0$ and $[M^{B^{S\cup W}_d}(x;r)\ne\sigma]$ if $c=1$; its maximum acceptance probability is $(1+\Delta)/2$. This gives an estimate of $\Delta$ with error at most $1/32$ and a pair $(x,W)$ with $|P_S(x)-P_{S\cup W}(x)|\ge\Delta-1/32$. If the estimate is at most $1/4$, stop and output $S$. Otherwise, $|P_S(x)-P_{S\cup W}(x)|>1/4-2/32=3/16$ for the pair found.
\item \emph{Covering.} Construct lists $C_d,\ldots,C_1$ of pairs, in this order, as described below.
\item \emph{Insertion.} For every $i$ and every pair $(w,Y)$ in $C_i$, add the strings of the bundle $w$ to $S$.
\end{enumerate}

\emph{Random runs.} Fix a round with the family $S$ and the pair $(x,W)$ found in its test. A \emph{run at the level~$i$} is a run of $M$ on $(x;r)$ with an oracle $B^T_d$, if $i=d$, or a run of $V_{i+1}$ on a pair $(q,s)$ with an oracle $B^T_i$, where $T\supseteq S$ is a family, the \emph{family} of the run; it may also be the \emph{empty} run, which makes no queries. We define random runs $R_d,\ldots,R_0$, where $R_i$ is at the level $i$; all choices below are uniform and independent. Let $R_d$ be the run of $M$ on $(x;r)$ with the family $S$ or $S\cup W$, according to a bit $b$, where $r$ is a random string of $M$. For $i=d,\ldots,1$, choose an index $j_i\in\{1,\ldots,J\}$ and a bit $c_i$, and let $T$ be the family of $R_i$. If $R_i$ makes at least $j_i$ queries, let $q_i$ be its $j_i$th query; otherwise, $q_i$ does not exist. A pair $(w,Y)$ of a bundle $w$ for the level $i$ and a family $Y$ that consists of bundles for the levels $1,\ldots,i-1$ \emph{covers} $q_i$ if $q_i$ exists and $V_i^{B^{S\cup Y}_{i-1}}(q_i,w_{|q_i|})=1$. The run $R_{i-1}$ is
\begin{enumerate}
\item[(a)] if $q_i$ exists and $q_i\in B^T_i$: the run of $V_i$ on $(q_i,s)$ with the family $T$, where $s$ is the first string of $T_{i,|q_i|}$, in a fixed order, with $V_i^{B^T_{i-1}}(q_i,s)=1$;
\item[(b)] if $q_i\notin B^T_i$, a pair of $C_i$ covers $q_i$, and $c_i=0$: the run of $V_i$ on $(q_i,w_{|q_i|})$ with the family $S\cup Y$, where $(w,Y)$ is the first pair of $C_i$ that covers $q_i$;
\item[(c)] if $q_i\notin B^T_i$, a pair of $C_i$ covers $q_i$, $c_i=1$, and $w_{|q_i|}\in S_{i,|q_i|}$ for the first such pair $(w,Y)$: the run of $V_i$ on $(q_i,w_{|q_i|})$ with the family $T$;
\end{enumerate}
and the empty run otherwise. Since $J$ is a power of two, $R_i$ and $q_i$ are determined by a uniformly distributed string $\rho_i$ that encodes $b$, $r$, $j_d,c_d,\ldots,j_{i+1},c_{i+1}$ and $j_i$; they are computable from $\rho_i$ in time polynomial in $n$ and in the sizes of $S$, $W$ and $C_d,\ldots,C_{i+1}$. The list $C_i$ is given by Lemma~\ref{lem:cover} for the circuit $F_i(\rho_i,(w,Y))$ that accepts if $q_i\notin B^T_i$ and $(w,Y)$ covers $q_i$; thus $C_i$ consists of $2h$ pairs.

\begin{claim}\label{cl:prouh-progress}
If a round does not stop, then it adds to some set $S_{i,m}$ the witness $w^*_{i,m}$, which was not in $S_{i,m}$ before the round.
\end{claim}
\begin{proof}
Suppose that a round does not stop and that every witness $w^*_{i,m}$ that is the string $w_m$ of a pair $(w,Y)$ in $C_i$ already belongs to $S_{i,m}$. For $0\le i\le d$, let $p_i$ be the probability that $R_i$ contains a wrong answer. Since the answers at the level~$0$ are never wrong, $p_0=0$. Since $|P_S(x)-P_{S\cup W}(x)|>3/16$, Claim~\ref{cl:prouh-basic} shows that, with probability more than $3/16-1/16=1/8$ over $r$, one of the runs of $M$ on $(x;r)$ with the families $S$ and $S\cup W$ contains a wrong answer; hence $p_d>1/16$.

Let $1\le i\le d$. Since $j_i$ is independent of $R_i$, and $R_i$ makes at most $t\le J$ queries, $q_i$ exists and has a wrong answer with probability at least $p_i/J$. Let $w^*$ be a bundle for the level $i$ with $w^*_m=w^*_{i,m}$ whenever $w^*_{i,m}$ is defined, and let $Y^*$ consist of such bundles for the levels $1,\ldots,i-1$. If $q_i$ exists and its answer is wrong and negative, then $q_i\in(\Pi_i)_\YES$; by Claim~\ref{cl:prouh-basic}(\ref{basic:good}), the answers of $B^{S\cup Y^*}_{i-1}$ to the queries of $V_i$ on $q_i$ are not wrong, so $(w^*,Y^*)$ covers $q_i$ by Claim~\ref{cl:prouh-basic}(\ref{basic:v}). By Lemma~\ref{lem:cover} for $(w^*,Y^*)$, the probability that $q_i$ exists, its answer is wrong and negative, and no pair of $C_i$ covers $q_i$ is at most $1/h$. Hence, with probability at least $p_i/J-1/h$, the query $q_i$ exists, its answer is wrong, and, if this answer is negative, a pair of $C_i$ covers $q_i$. In this case, $R_{i-1}$ contains a wrong answer for at least one value of $c_i$. Indeed, let $T$ be the family of $R_i$.
\begin{itemize}
\item If $q_i\in B^T_i$, then $q_i\in(\Pi_i)_\NO$, and the run $R_{i-1}$ of~(a) accepts. By Claim~\ref{cl:prouh-basic}(\ref{basic:v}), it contains a wrong answer.
\item If $q_i\notin B^T_i$, then $q_i\in(\Pi_i)_\YES$; let $(w,Y)$ be the first pair of $C_i$ that covers $q_i$. If $w_{|q_i|}\ne w^*_{i,|q_i|}$, then, for $c_i=0$, the run $R_{i-1}$ of~(b) accepts $q_i$ with a witness different from $w^*_{i,|q_i|}$, and it contains a wrong answer by Claim~\ref{cl:prouh-basic}(\ref{basic:v}). If $w_{|q_i|}=w^*_{i,|q_i|}$, then $w^*_{i,|q_i|}\in S_{i,|q_i|}$ by our assumption, and, for $c_i=1$, $R_{i-1}$ is the run~(c) of $V_i$ on $(q_i,w^*_{i,|q_i|})$ with the oracle $B^T_{i-1}$. Since $S\subseteq T$ and $q_i\notin B^T_i$, this run rejects, and it contains a wrong answer by Claim~\ref{cl:prouh-basic}(\ref{basic:v}).
\end{itemize}
Since $c_i$ is independent of the other choices, $p_{i-1}\ge\frac12(p_i/J-1/h)$, that is, $p_i\le2Jp_{i-1}+J/h$. Since $p_0=0$, induction on $i$ gives $p_i\le((2J)^i-1)/h$. Hence $p_d<(2J)^d/h=1/32$, which contradicts $p_d>1/16$.
\end{proof}

\emph{Termination and the output.} For all possible answers of the oracle, at most $d(t+1)$ rounds do not stop, by Claim~\ref{cl:prouh-progress}, since the size of $S^*$ is at most $d(t+1)$; the procedure stops after $d(t+1)+1$ rounds in any case. Every round adds at most $2hd(t+1)$ strings to $S$. Hence the sizes of $S$, of all lists, and of all circuits used are bounded by a polynomial in $n$, which does not depend on the answers of the oracle. When the procedure stops at a test, $\Delta\le1/4+1/32$. Taking $W$ with $S\cup W\supseteq S^*$, we obtain, for every $x\in\bit^n$,
\[
 |P_S(x)-L(x)|\le|P_S(x)-P_{S\cup W}(x)|+|P_{S\cup W}(x)-L(x)|\le\frac14+\frac1{32}+\frac1{32}=\frac5{16}.
\]

\emph{The containment in $\P^{\prMA}$.} On input $x$, run the procedure for $n=|x|$, and ask the query $(x,S)$ to the problem in $\pr\BPP\subseteq\prMA$ that is positive if $P_S(x)\ge11/16$ and negative if $P_S(x)\le5/16$; output the answer. All guarantees hold for all possible answers, and the oracles combine into one problem in $\prMA$.

\emph{The containment in $\OMIN$.} By Lemma~\ref{lem:prma-l2p}, there is a language $H\in\LtP$ consistent with $\Gamma_{\mathrm{opt}}$. With the oracle $H$, the procedure computes from $1^n$ in deterministic polynomial time a family $S_n$ with $|P_{S_n}(x)-L(x)|\le5/16$ for every $x\in\bit^n$. Let $a_n$ be an encoding of $S_n$ of a fixed polynomial length, and let $Z=\{1^{\langle n,i\rangle}:\text{the $i$th bit of $a_n$ is }1\}$, where $\langle n,i\rangle=(n+i)(n+i+1)/2+i$. Then $Z\in\P^H\subseteq\LtP$ by~\cite[Lemma~3.1]{HV26b}, and $Z\in\P^Z\subseteq\OMIN$ by~\cite[Lemma~3.2]{HV26b}, since $Z$ is tally. A machine with the oracle $Z$ reads $a_n$ and runs $M^{B^{S_n}_d}$ on $x$; it errs with probability at most $5/16<1/2$. By amplification, $L\in\BPP^Z\subseteq\BPP^{\OMIN}=\OMIN$~\cite[Theorem~3.4 and Corollary~6.13]{HVW26}.
\end{proof}

Theorem~\ref{th:prouh} holds also for access through a consistent language (Remark~\ref{rem:consistent-prouh}).

\begin{remark}\label{rem:prouh-vv}
An input-oblivious analogue $\ONP\subseteq\BPP^{\pr\OUP}$ of the Valiant--Vazirani theorem would give $\ONP\subseteq\OMIN$ by Theorem~\ref{th:prouh}; whether $\ONP\subseteq\OMIN$ is open~\cite[Remark~2.17]{HV26a}. Isolation by random hashing does not give oblivious witnesses, since the isolated witness depends on the input. Also, $\BPP^{\prONP}\subseteq\OMIN$ would imply $\ONP\subseteq\OMIN$, and our proof does not extend to $\prONP$: it uses the uniqueness of the oblivious witnesses to bound the number of rounds, and for a problem in $\prONP$, a witness on a covering list need not be the oblivious one.
\end{remark}

\section*{Acknowledgements}
This paper started as a follow-up to~\cite{HVW26}. We are indebted to Ryan Williams, with whom we started the study of unambiguous oblivious classes in that paper.

\phantomsection

\appendix

\section{Access through a consistent language}\label{sec:consistent}

For a probabilistic machine with loose access to a promise problem $\Pi$, the language consistent with $\Pi$ that gives the answers may depend on the random string, and Definition~\ref{def:rand} requires a common set of forcing random strings for all such languages. Buhrman and Fortnow~\cite[Definition~6]{BF99} use another definition, where the language is fixed before the random string.

\begin{definition}\label{def:consistent}
Let $\Pi$ be a promise problem and $L$ a language. A probabilistic polynomial-time oracle machine $M$ decides $L$ \emph{with bounded error with access to $\Pi$ through a consistent language} if $\Pr_h[M^O(x;h)=L(x)]\ge3/4$ for every $x$ and every language $O$ consistent with $\Pi$. It decides $L$ \emph{with zero error with access to $\Pi$ through a consistent language} if its outputs are in $\{0,1,\dontknow\}$, $M^O(x;h)\in\{L(x),\dontknow\}$ for every $x$, every random string $h$, and every language $O$ consistent with $\Pi$, and $\Pr_h[M^O(x;h)=L(x)]\ge1/2$ for every $x$ and every such $O$.
\end{definition}

The definition of~\cite{BF99} even allows the machine to depend on the consistent language; we use one machine for all consistent languages. A machine that witnesses $L\in\BPP^\Pi$ (respectively, $L\in\ZPP^\Pi$) decides $L$ with bounded error (respectively, zero error) with access to $\Pi$ through a consistent language. Thus Definition~\ref{def:consistent} imposes a weaker requirement than Definition~\ref{def:rand}, and upper bounds for it are stronger. The two requirements differ in the order of the quantifiers over the random strings and over the consistent languages, and we do not know whether they define the same classes in general. As noted already in~\cite[Section~2.1]{HV26a}, beyond deterministic polynomial-time machines, the connection between the two modes of access is much less clear. The success probabilities are amplified for every consistent language separately.

Our containments with a promise oracle only on the right-hand side, such as $\BPP^{\ONP}\subseteq\ZPP^{\prONP}$, hold a fortiori with access through a consistent language. We now show that our other results with promise oracles also hold for it, except Theorem~\ref{th:adaptive-prma}, which we show only for machines that make their queries nonadaptively.

\begin{theorem}\label{th:consistent-o2}
Let $\Pi\in\prOtP$, and let a probabilistic polynomial-time oracle machine decide a language $L$ with bounded error with access to $\Pi$ through a consistent language. Then $L\in\OtP$.
\end{theorem}
\begin{proof}
Let $M$ be the machine, and let $V$ be a predicate for $\Pi$ with irrefutable certificates $a^*_N$ and $b^*_N$ for the length $N$: for every $q\in\bit^N$, if $q\in\Pi_\YES$, then $V(q,a^*_N,b)=1$ for every $b$, and if $q\in\Pi_\NO$, then $V(q,a,b^*_N)=0$ for every $a$. By amplification for every consistent language separately, we may assume that $\Pr_h[M^O(x;h)=L(x)]\ge7/8$ for every $x$ and every language $O$ consistent with $\Pi$. Fix $n$, and let $m$ be the length of the random strings of $M$ on inputs of length $n$.

A \emph{bundle} $W$ consists of a pair $(a^W_N,b^W_N)$ of candidate certificates for every length $N$ of the queries of $M$ on inputs of length $n$; let $W^*$ be the bundle of the pairs $(a^*_N,b^*_N)$, and let $\beta$ be the length of the bundles. For bundles $W$ and $Z$, let $O_{W,Z}$ be the language that contains a string $q$ of such a length $N$ if
\[
 \bigl(V(q,a^W_N,b^W_N)\land V(q,a^W_N,b^Z_N)\bigr)\lor\bigl(V(q,a^Z_N,b^W_N)\land V(q,a^Z_N,b^Z_N)\bigr),
\]
that is, if one of the two candidate yes-certificates is accepted together with both candidate no-certificates, and that coincides with $\Pi_\YES$ at the other lengths. Clearly, $O_{W,Z}=O_{Z,W}$. Moreover, $O_{W^*,Z}$ is consistent with $\Pi$ for every bundle $Z$: every query in $\Pi_\YES$ satisfies the first disjunct, and for a query $q\in\Pi_\NO$, we have $V(q,a,b^*_N)=0$ for every $a$, so neither disjunct holds. Hence $\Pr_h[M^{O_{W^*,Z}}(x;h)=L(x)]\ge7/8$ for every $x\in\bit^n$ and every bundle $Z$.

By the Chernoff bound (see~\cite[Corollary~A.15]{AB09}), there is an odd integer $k=O(n+\beta+m)$ such that at most $k/2$ of $k$ independent events of probability at least $7/8$ each occur with probability less than $2^{-(n+\beta+m)}$. For a fixed $x\in\bit^n$, a fixed bundle $Z$, a fixed $s\in\bit^m$, and independent uniformly distributed $r_1,\ldots,r_k\in\bit^m$, the strings $r_i\oplus s$ are independent and uniformly distributed. Hence at most $k/2$ of them satisfy $M^{O_{W^*,Z}}(x;r_i\oplus s)=L(x)$ with probability less than $2^{-(n+\beta+m)}$. By the union bound over $x$, $Z$ and $s$, there is a list $R_n=(r_1,\ldots,r_k)$ such that, for every $x\in\bit^n$, every bundle $Z$, and every $s\in\bit^m$, more than half of the strings $r_i\oplus s$ satisfy $M^{O_{W^*,Z}}(x;r_i\oplus s)=L(x)$.

The certificates of the $\OtP$ verifier are pairs $(W,R)$ of a bundle and a list of $k$ strings of length $m$. Let
\[
 V'(x,(W,R),(Z,S))=\mathrm{Maj}\bigl\{M^{O_{W,Z}}(x;r_i\oplus s_j):1\le i,j\le k\bigr\},
\]
where $R=(r_1,\ldots,r_k)$ and $S=(s_1,\ldots,s_k)$; it is computable in polynomial time, since every query is answered by four evaluations of $V$. Let $y_n=z_n=(W^*,R_n)$, and let $x\in\bit^n$. If $(W,R)=(W^*,R_n)$, then for every $j$, more than half of the strings $r_i\oplus s_j$ satisfy $M^{O_{W^*,Z}}(x;r_i\oplus s_j)=L(x)$, so more than half of the $k^2$ values are equal to $L(x)$. If $(Z,S)=(W^*,R_n)$, then $O_{W,Z}=O_{W^*,W}$, and for every $i$, more than half of the strings $s_j\oplus r_i$ satisfy $M^{O_{W^*,W}}(x;s_j\oplus r_i)=L(x)$, with the same conclusion. Thus $x\in L$ implies $V'(x,y_n,z)=1$ for every $z$, and $x\notin L$ implies $V'(x,y,z_n)=0$ for every $y$. Hence $L\in\OtP$.
\end{proof}

The proof of Proposition~\ref{prop:bpp-o2} does not give Theorem~\ref{th:consistent-o2}: with access through a consistent language, the random strings that give the correct output may depend on the consistent language, and the list $R_n$ would have to work for all of them at once. In the proof of Theorem~\ref{th:consistent-o2}, the answers are given by the languages $O_{W,Z}$, which are determined by bundles, and the union bound runs over the bundles.

\begin{proposition}\label{prop:consistent-ma}
Let $\Pi\in\sOprMA$ (respectively, $\Pi\in\prOMA$), and let a probabilistic polynomial-time oracle machine $M$ decide a language $L$ with bounded error with access to $\Pi$ through a consistent language. Then $L\in\BPP^{\ONP}$ (respectively, $L$ is decided with bounded error with access to a problem in $\prONP$ through a consistent language).
\end{proposition}
\begin{proof}
By amplification, $\Pr_h[M^O(x;h)=L(x)]\ge7/8$ for every $x$ and every language $O$ consistent with $\Pi$. Let $\Gamma$, the machine $M'$, and the good blocks be as in the proof of Theorem~\ref{th:oblivious-ma}, and let $O'$ be a language consistent with $\Gamma$. If the block $\beta$ is good, then $M'^{O'}(x;h,\beta)=M^{O_\beta}(x;h)$, where the language $O_\beta$ is consistent with $\Pi$ and does not depend on $h$. Since $h$ and $\beta$ are independent, $\Pr_{h,\beta}[M'^{O'}(x;h,\beta)=L(x)]\ge\frac78\cdot\frac78>\frac34$ for every $x$. In the strict case, $\Gamma=(K,\overline K)$ for a language $K\in\ONP$, and $L\in\BPP^K$.
\end{proof}

\begin{corollary}\label{cor:same}
For oracles in $\prOtP$ and in $\sOprMA$, the two definitions give the same classes. Namely, for a language $L$, the following conditions are equivalent: $L\in\OtP$; $L\in\BPP^{\prOtP}$; $L\in\ZPP^{\prOtP}$; $L$ is decided with bounded error, or with zero error, with access to a problem in $\prOtP$ through a consistent language. Also, the following conditions are equivalent: $L\in\BPP^{\ONP}$; $L\in\BPP^{\sOprMA}$; $L$ is decided with bounded error with access to a problem in $\sOprMA$ through a consistent language.
\end{corollary}
\begin{proof}
A machine that witnesses membership in $\BPP^\Pi$ or in $\ZPP^\Pi$ decides the language with access to $\Pi$ through a consistent language, and a zero-error machine gives a bounded-error one: run it twice and output~$0$ if both runs output~$\dontknow$. For $\prOtP$, it remains to use Proposition~\ref{prop:bpp-o2} and Theorem~\ref{th:consistent-o2}; for $\sOprMA$, Theorem~\ref{th:oblivious-ma} and Proposition~\ref{prop:consistent-ma}.
\end{proof}

\begin{remark}\label{rem:consistent-closure}
Theorem~\ref{th:closure} holds also for the class of languages decided with zero error with access to a problem in $\prONP$ through a consistent language, with the same proof. In the first part, the language $O$ is consistent with $\Pi$, so the machine outputs $L(x)$ with probability at least $1/2$ with this oracle. In the second part, the bounds on the probability that a pool fails and on the probability that the simulated machine outputs~$\dontknow$ hold for every consistent language separately. The last part uses Theorem~\ref{th:small-circuit} and the second part.
\end{remark}

\begin{proposition}\label{prop:consistent-prma}
Let $\Pi\in\prONP$, and let a probabilistic polynomial-time oracle machine $M$ that computes all its queries before it receives the answers decide a language $L$ with bounded error with access to $\Pi$ through a consistent language. Then $L\in\P^{\prMA}$.
\end{proposition}
\begin{proof}
By amplification, $\Pr_r[M^O(x;r)\ne L(x)]\le1/8$ for every $x$ and every language $O$ consistent with $\Pi$. Let $V$ be a verifier for $\Pi$, let $x$ be an input, and let $t\ge1$ bound both the number and the lengths of the queries of $M$ on $x$. Let $V_w$ and $w^*$ be as in the proof of Theorem~\ref{th:adaptive-prma}, and let $J$ be the power of two with $t\le J<2t$. For $j\le J$, let $\mathrm{Q}_j(r)$ be the $j$th query of $M(x;r)$, if there is such a query; it does not depend on the answers. Apply Lemma~\ref{lem:cover} with $h=16J$ to the circuit $F((r,j),w)$ that accepts if $\mathrm{Q}_j(r)$ exists and $V_w(\mathrm{Q}_j(r))=1$, where $j$ is uniformly distributed in $\{1,\ldots,J\}$, and let $U$ be the disjunction of the predicates $V_u$ for the bundles $u$ on the resulting list. For $w=w^*$, the lemma gives
\[
 \Pr_{r,j}\bigl[\mathrm{Q}_j(r)\text{ exists},\ \mathrm{Q}_j(r)\in\Pi_\YES,\text{ and }U(\mathrm{Q}_j(r))=0\bigr]\le\frac1{16J}.
\]
By the union bound over $j$, with probability at least $1-J\cdot\frac1{16J}=\frac{15}{16}$ over $r$, the predicate $U$ accepts every query of $M(x;r)$ in $\Pi_\YES$. Then the answers of $U$ to the queries of $M(x;r)$ coincide with those of the language $O_U=\{q:U(q)=1\}\cup\Pi_\YES$, which is consistent with $\Pi$, since $U$ rejects every query in $\Pi_\NO$, and does not depend on $r$. Hence $\Pr_r[M^U(x;r)=L(x)]\ge1-\frac18-\frac1{16}>\frac34$, and a final query to a problem in $\pr\BPP\subseteq\prMA$ distinguishes the probabilities at least $3/4$ and at most $1/4$ of output~$1$. All guarantees hold for all possible answers, and the oracles combine into one problem in $\prMA$.
\end{proof}

For an adaptive machine, the queries depend on the answers, and hence on the predicates that give them. Therefore, the proof of Theorem~\ref{th:adaptive-prma} constructs a different predicate $U_j$ for every position $j$ of a query, and the answers on different random strings are then given by different languages consistent with $\Pi$. We do not know whether Theorem~\ref{th:adaptive-prma} holds for adaptive machines with access through a consistent language.

\begin{remark}\label{rem:consistent-prouh}
Theorem~\ref{th:prouh} holds also for access through a consistent language, with the same proof. Indeed, by amplification for every consistent language separately, \eqref{eq:prouh-error} holds for every language $O$ consistent with $\Pi$. The proof of Theorem~\ref{th:prouh} uses the bounded error of $M$ only through~\eqref{eq:prouh-error}, and only for the languages $\langle B^T_d\rangle_d$, one for every family $T$, which do not depend on the random string. In particular, $\P^{\prMA}$ contains every language decided with bounded error with access to a problem in $\pr\OUP$ through a consistent language, also by an adaptive machine (compare Proposition~\ref{prop:consistent-prma}).
\end{remark}

\end{document}